\documentclass{egpubl}
\usepackage{eurovis2027}

\SpecialIssueSubmission    % uncomment for submission to , special issue
\CGFccby
\usepackage[T1]{fontenc}
\usepackage{dfadobe}  

\usepackage{cite}  % comment out for biblatex with backend=biber
\BibtexOrBiblatex
\electronicVersion
\PrintedOrElectronic
\ifpdf \usepackage[pdftex]{graphicx} \pdfcompresslevel=9
\else \usepackage[dvips]{graphicx} \fi

\usepackage{egweblnk}
\usepackage[svgnames]{xcolor}
\usepackage{fca}
\usepackage{booktabs}
\usepackage{tikz}
\newsavebox{\latbox}
\newlength{\latheight}
\usetikzlibrary{calc, angles, arrows.meta}
\usepackage{amsmath, amssymb}

\usepackage{amsthm}
\usepackage{bm}
\usepackage{subcaption}
\usepackage{varwidth}
\DeclareCaptionFormat{hangcenter}{\centering\settowidth{\dimen0}{#1#2}%
  \mbox{#1#2}\begin{varwidth}[t]{\dimexpr\linewidth-\dimen0\relax}\raggedright #3\end{varwidth}\par}

\newcommand{\R}{\mathbb{R}}

\newcommand{\Scl}{\mathbb{S}} % \S already defined

\newcommand{\ie}{i.\,e.\xspace}

\newcommand{\eg}{e.\,g.\xspace}
\newcommand{\wrt}{w.\,r.\,t.\xspace}
\newcommand{\K}{\mathbb{K}}

\newcommand{\uB}{\underline{\mathfrak{B}}}
\newcommand{\BB}{\mathfrak{B}}

\newcommand{\EC}{\operatorname{EC}} % edge crossings
\newcommand{\CA}{\operatorname{CA}} % crossing angle
\newcommand{\LC}{\operatorname{LC}} % layer consistency
\newcommand{\SY}{\operatorname{SY}} % symmetry
\newcommand{\FE}{\operatorname{FE}} % flattest edge
\newcommand{\SE}{\operatorname{SE}} % slope economy
\newcommand{\SP}{\operatorname{SP}} % slope parallelism
\newcommand{\EH}{\operatorname{EH}} % edge length harmony
\newcommand{\SC}{\operatorname{SC}} % slope conformance
\renewcommand{\CL}{\operatorname{CL}} % chain linearity
\newcommand{\NE}{\operatorname{NE}} % node edge conflict
\newcommand{\NN}{\operatorname{NN}} % node node conflict
\newcommand{\EE}{\operatorname{EE}} % edge edge conflict
\newcommand{\NS}{\operatorname{NS}} % nested suitability

\theoremstyle{definition}

\theoremstyle{plain}

\DeclareMathOperator{\REP}{rep}

\DeclareMathOperator{\POS}{pos}
\DeclareMathOperator{\VEC}{vec}

\newcommand{\XX}{\mathcal{X}}

\newcommand{\Kmv}{\dot{\mathbb{K}}}

\renewcommand{\DC}{\mathrel{\dot{\cup}}}

\newcommand{\UBB}{\underline{\BB}}

\let\cref\Cref
\newcommand{\CO}{\operatorname{CO}} % order consistency across views
\title[Quality Metrics for Lattice Drawings and Their Consistency Across Scaled Views]{Quality Metrics for Lattice Drawings\\ and Their Consistency Across Scaled Views}

\author[M. Nöhre, A. Sharma \& G. Stumme]
{
  Marcel Nöhre$^{1,2}$, Anurag Sharma$^{1,2}$ and Gerd Stumme$^{1,2}$ \\
  \parbox{\textwidth}{
    \centering 
    $^1$Knowledge \& Data Engineering Group, University of Kassel, Germany\\
    $^2$Interdisciplinary Research Center for Information Systems Design, University of Kassel, Germany
  }
}

\teaser{
  \centering
  \includegraphics[width=\linewidth]{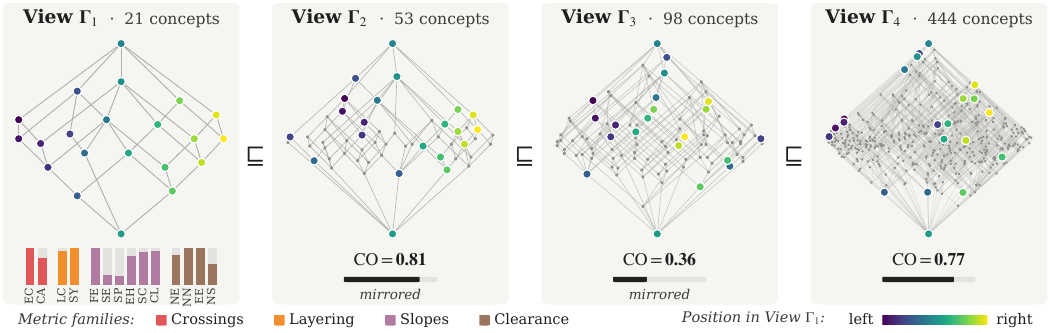}
  \caption{DimDraw drawings of four views of the Olympic sports context (2024--2028). All four views are evaluated using the 14 quality metrics, while views $\Gamma_2$, $\Gamma_3$, and $\Gamma_4$ are additionally evaluated for order consistency ($\CO$) \wrt view $\Gamma_1$.}
  \label{fig:teaser}
}

\begin{document}

\maketitle

\begin{abstract}
  Concept lattices are a powerful tool for data analysis in Formal Concept Analysis. Drawing readable line diagrams of concept lattices requires balancing competing criteria, making the search for good layouts challenging. Yet existing graph-drawing metrics do not account for the structural constraints of lattices. We introduce 14 lattice-specific quality metrics in four families, covering edge crossings, layering, slopes, and visual clearance, and use them to benchmark eight drawing algorithms.

  Building on this, we address a follow-up problem: real-world data often yield concept lattices too large for a readable line diagram. Scale-measures address this by providing coarser views whose formal concepts are also concepts of the full lattice. When moving from coarser to finer views, readers keep the relative positions of shared concepts as a reference. Preserving their left-to-right order across views helps readers recognize familiar concepts in the finer views. To measure how well drawing algorithms preserve this order, we introduce order consistency and evaluate it against a permutation-based null model.

  DimDraw performs best overall on the 14 lattice-specific quality metrics, closely followed by DimFlux, which improves visual clearance at the cost of less consistent slopes. On the scaled views, DimDraw again performs best overall, while DimFlux ranks first on order consistency, though not significantly ahead of DimDraw and Sugiyama.


\end{abstract}

%%%%%%%%%%%%%%%%%%%%%%%%%%%%%%%%%%%%%%%%%%%%%%%%%%%%%%%%%%%%%%%%%%%%%%%%%%%%%%%%
\section{Introduction}
\label{sec:introduction}
%%%%%%%%%%%%%%%%%%%%%%%%%%%%%%%%%%%%%%%%%%%%%%%%%%%%%%%%%%%%%%%%%%%%%%%%%%%%%%%%
Formal Concept Analysis (FCA)~\cite{Wille1982, GanterFCA2024} is a human-centered framework that derives structured hierarchies, called concept lattices, from objects and attributes, visualizing relationships through line diagrams. However, many real-world lattices are too large to be drawn as a readable line diagram. To manage this complexity without selecting individual concepts~\cite{Klimushkin2010, Kuznetsov2018}, scale-measures~\cite{Hanika2021, Hanika2022} reduce a lattice to a smaller, manageable size while preserving its structural properties. These simplified views naturally form a sequence from coarse to fine. Each view is itself a concept lattice, so the drawing quality of its line diagram can be evaluated just as for the original lattice. Yet computing and quantifying readable layouts remain challenging. Since aesthetic criteria compete with each other, algorithms cannot optimize all of them at once, and universal graph-drawing metrics fail to capture the structural constraints of lattices.

In this work, after recalling the preliminaries (Sec.~\ref{sec:preliminaries}), we start with the general problem of drawing quality: we introduce lattice-specific quality metrics (Sec.~\ref{sec:metrics}) and use them to benchmark existing drawing algorithms. Building on this, we turn to scaled views, where an additional problem arises: while the order relation already fixes the vertical arrangement of shared concepts, their left-to-right order is free and should be preserved across coarser and finer views so readers can recognize them, which we call order consistency (Sec.~\ref{sec:consistency}). We then present the experimental design (Sec.~\ref{sec:experimental_design}) and results (Sec.~\ref{sec:results}) for both problems, followed by limitations (Sec.~\ref{sec:limitations}) and conclusions (Sec.~\ref{sec:conclusion}). Our contributions are:
\begin{itemize}
    \item We propose \textbf{lattice-specific quality metrics}.
    \item We \textbf{benchmark drawing algorithm quality} against \textbf{structural properties} such as distributivity.
    \item We investigate the \textbf{order consistency} of layout algorithms across \textbf{scaled views}.
\end{itemize}

%%%%%%%%%%%%%%%%%%%%%%%%%%%%%%%%%%%%%%%%%%%%%%%%%%%%%%%%%%%%%%%%%%%%%%%%%%%%%%%%
\section{Preliminaries}
\label{sec:preliminaries}
%%%%%%%%%%%%%%%%%%%%%%%%%%%%%%%%%%%%%%%%%%%%%%%%%%%%%%%%%%%%%%%%%%%%%%%%%%%%%%%%
We recall ordered sets~\cite{Birkhoff1967, Davey2002}, Formal Concept Analysis, line diagrams~\cite{Wille1982, GanterFCA2024}, and scales~\cite{GanterScaling1989}.

%%%%%%%%%%%%%%%%%%%%%%%%%%%%%%%%%%%%%%%%%%%%%%%%%%%%%%%%%%%%%%%%%%%%%%%%%%%%%%%%
\subsection{Ordered sets}
\label{subsec:ordered_sets}
%%%%%%%%%%%%%%%%%%%%%%%%%%%%%%%%%%%%%%%%%%%%%%%%%%%%%%%%%%%%%%%%%%%%%%%%%%%%%%%%
An \emph{ordered set} is a pair $(P, \leq)$, where $P$ is a set with a binary order relation $\leq$ that is reflexive ($p \leq p$), antisymmetric ($p \leq q \text{ and } q \leq p \text{ implies } p = q$), and transitive ($p \leq q \text{ and } q \leq z \text{ implies } p \leq z$). Two elements $p, q \in P$ are \emph{comparable} if $p \leq q$ or $q \leq p$, otherwise they are \emph{incomparable} $p \parallel q$. If all pairs are comparable, $(P, \leq)$ is a \emph{totally ordered set}, or simply a \emph{chain}. The \emph{covering relation} $\prec$ is defined by $p \prec q$ whenever $p < q$ and no element $z \in P$ satisfies $p < z < q$; \ie, $\prec$ is the transitive-reflexive reduction of $\leq$. Then $p$ is a \emph{lower cover} of $q$ and $q$ an \emph{upper cover} of $p$.

A \emph{lattice} $L$ is a special case of an ordered set in which every two elements $p, q \in L$ have a unique least upper bound, denoted as their \emph{join} ($p \vee q$), and a unique greatest lower bound, denoted as their \emph{meet} ($p \wedge q$). A lattice is \emph{bounded} if it contains a least element $\bot$ and a greatest element $\top$, satisfying $\bot \leq p \leq \top$ for all $p \in L$; every finite lattice is trivially bounded. If every subset $S \subseteq L$ admits a join $\bigvee S$ and a meet $\bigwedge S$, the lattice is called \emph{complete}.

%%%%%%%%%%%%%%%%%%%%%%%%%%%%%%%%%%%%%%%%%%%%%%%%%%%%%%%%%%%%%%%%%%%%%%%%%%%%%%%%
\subsection{Formal Concept Analysis}
\label{subsec:fca}
%%%%%%%%%%%%%%%%%%%%%%%%%%%%%%%%%%%%%%%%%%%%%%%%%%%%%%%%%%%%%%%%%%%%%%%%%%%%%%%%
A \emph{formal context} is a triple $\K := \GMI$, consisting of a set $G$ of \emph{objects}, a set $M$ of \emph{attributes}, and a binary \emph{incidence relation} $I \subseteq G \times M$. For an object $g \in G$ and an attribute $m \in M$, we write $g \relI m$ (or $(g,m) \in I$) to indicate that object $g$ has attribute $m$. For any subset of objects $A \subseteq G$ and attributes $B \subseteq M$, we define the \emph{derivation operators}:
\[
A^{\prime} := \{m \in M \mid \forall g \in A\colon g \relI m\} \enspace, \quad B^{\prime} := \{g \in G \mid \forall m \in B\colon g \relI m\} \enspace.
\]
A \emph{formal concept} is a pair $(A, B)$ consisting of an \emph{extent} $A \subseteq G$ and an \emph{intent} $B \subseteq M$ such that $A^{\prime} = B$ and $B^{\prime} = A$. The set of all formal concepts of $\GMI$ is denoted by $\BGMI$. Ordering $\BGMI$ by set inclusion of the extents yields a complete lattice $\BVGMI := (\BGMI, \leq)$, called the \emph{concept lattice}, where $(A_1, B_1) \leq (A_2, B_2) \iff A_1 \subseteq A_2$.

%%%%%%%%%%%%%%%%%%%%%%%%%%%%%%%%%%%%%%%%%%%%%%%%%%%%%%%%%%%%%%%%%%%%%%%%%%%%%%%%
\subsection{Line Diagrams}
\label{subsec:line_diagrams}
%%%%%%%%%%%%%%%%%%%%%%%%%%%%%%%%%%%%%%%%%%%%%%%%%%%%%%%%%%%%%%%%%%%%%%%%%%%%%%%%
A \emph{line diagram} $\Gamma$ of a concept lattice $(\BB(\K), \leq)$ is the directed graph $(V, E) := (\BB(\K), \prec)$ with a placement $\POS \colon V \to \R^2$, where $p \prec q$ implies $\POS(p)_y < \POS(q)_y$. Edges are straight lines, and since all edges are directed upward, arrowheads are omitted by convention. No node may lie on an edge not incident to it, including the drawn radius of each node. The label of each object $g$ is positioned below the node of its object concept $(\{g\}'', \{g\}')$ and the label of each attribute $m$, in italics, above the node of its attribute concept $(\{m\}', \{m\}'')$, so that a concept's extent consists of the objects at or below its node and its intent of the attributes at or above it.

As a special class of line diagrams in FCA, \emph{additive line diagrams} assign vectors $\VEC(s) \in \R^2$ to elements of a generating set $S$. The position of a concept $(A, B)$ is given by:
\[
\POS(A, B) := \sum_{s \in \REP(A, B)} \VEC(s) \enspace,
\]
where $\REP$ represents each concept as a subset of $S$, \eg, $A$ (object-additive), $M \setminus B$ (attribute-additive), or $A \DC (M \setminus B)$ (doubly-additive). Positive $y$-components guarantee valid, order-preserving diagrams with parallelograms, shifting the layout challenge from positioning nodes to finding a suitable vector assignment $\VEC$. 

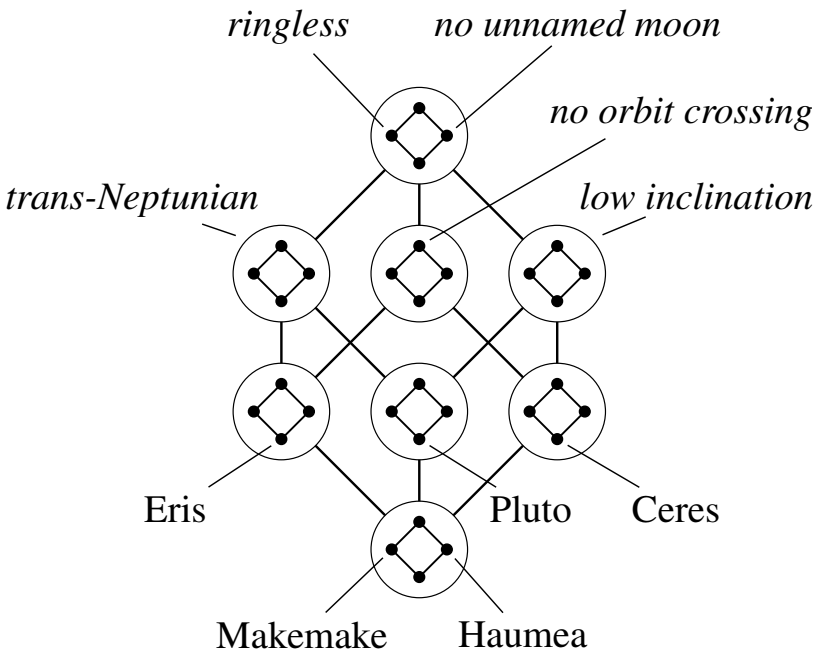
\begin{figure*}[t]
    \centering
    \begin{minipage}{0.31\textwidth}
        \centering
        \sbox{\latbox}{\resizebox{\linewidth}{!}{\begin{tikzpicture}[
    scale=1,
    every node/.style={circle, fill=white, draw=black, line width=0.9pt, inner sep=0pt, minimum size=6pt},
    edge/.style={line width=0.6pt, black}
  ]

  % coordinates
  \coordinate (n0) at (0.000, 3.300);
  \coordinate (n1) at (-2.700, 1.500);
  \coordinate (n2) at (2.700, 1.500);
  \coordinate (n3) at (0.000, 2.300);
  \coordinate (n4) at (1.000, 2.300);
  \coordinate (n5) at (-1.000, 2.300);
  \coordinate (n6) at (0.000, -0.300);
  \coordinate (n7) at (-2.700, 0.500);
  \coordinate (n8) at (2.700, 0.500);
  \coordinate (n9) at (-1.700, 0.500);
  \coordinate (n10) at (3.700, 0.500);
  \coordinate (n11) at (1.000, 1.300);
  \coordinate (n12) at (-3.700, 0.500);
  \coordinate (n13) at (1.700, 0.500);
  \coordinate (n14) at (-1.000, 1.300);
  \coordinate (n15) at (0.000, 1.300);
  \coordinate (n16) at (0.000, -1.300);
  \coordinate (n17) at (1.000, -1.300);
  \coordinate (n18) at (-1.700, -0.500);
  \coordinate (n19) at (3.700, -0.500);
  \coordinate (n20) at (-1.000, -1.300);
  \coordinate (n21) at (-3.700, -0.500);
  \coordinate (n22) at (1.700, -0.500);
  \coordinate (n23) at (-2.700, -0.500);
  \coordinate (n24) at (2.700, -0.500);
  \coordinate (n25) at (0.000, 0.300);
  \coordinate (n26) at (1.000, -2.300);
  \coordinate (n27) at (-1.000, -2.300);
  \coordinate (n28) at (0.000, -2.300);
  \coordinate (n29) at (-2.700, -1.500);
  \coordinate (n30) at (2.700, -1.500);
  \coordinate (n31) at (0.000, -3.300);

  % edges (covering relations)
  \draw[line width=0.6pt] (n4) -- (n9);
  \draw[line width=0.6pt] (n18) -- (n26);
  \draw[line width=0.6pt] (n0) -- (n5);
  \draw[line width=0.6pt] (n14) -- (n22);
  \draw[line width=0.6pt] (n9) -- (n17);
  \draw[line width=0.6pt] (n15) -- (n23);
  \draw[line width=0.6pt] (n6) -- (n20);
  \draw[line width=0.6pt] (n5) -- (n12);
  \draw[line width=0.6pt] (n24) -- (n28);
  \draw[line width=0.6pt] (n15) -- (n25);
  \draw[line width=0.6pt] (n7) -- (n21);
  \draw[line width=0.6pt] (n3) -- (n8);
  \draw[line width=0.6pt] (n12) -- (n20);
  \draw[line width=0.6pt] (n5) -- (n14);
  \draw[line width=0.6pt] (n22) -- (n30);
  \draw[line width=0.6pt] (n23) -- (n29);
  \draw[line width=0.6pt] (n24) -- (n30);
  \draw[line width=0.6pt] (n25) -- (n29);
  \draw[line width=0.6pt] (n16) -- (n26);
  \draw[line width=0.6pt] (n0) -- (n2);
  \draw[line width=0.6pt] (n1) -- (n12);
  \draw[line width=0.6pt] (n27) -- (n31);
  \draw[line width=0.6pt] (n10) -- (n24);
  \draw[line width=0.6pt] (n7) -- (n16);
  \draw[line width=0.6pt] (n29) -- (n31);
  \draw[line width=0.6pt] (n20) -- (n28);
  \draw[line width=0.6pt] (n4) -- (n11);
  \draw[line width=0.6pt] (n21) -- (n27);
  \draw[line width=0.6pt] (n14) -- (n21);
  \draw[line width=0.6pt] (n10) -- (n17);
  \draw[line width=0.6pt] (n2) -- (n13);
  \draw[line width=0.6pt] (n11) -- (n25);
  \draw[line width=0.6pt] (n3) -- (n14);
  \draw[line width=0.6pt] (n22) -- (n27);
  \draw[line width=0.6pt] (n21) -- (n29);
  \draw[line width=0.6pt] (n1) -- (n7);
  \draw[line width=0.6pt] (n2) -- (n6);
  \draw[line width=0.6pt] (n8) -- (n22);
  \draw[line width=0.6pt] (n10) -- (n19);
  \draw[line width=0.6pt] (n11) -- (n18);
  \draw[line width=0.6pt] (n30) -- (n31);
  \draw[line width=0.6pt] (n3) -- (n7);
  \draw[line width=0.6pt] (n5) -- (n13);
  \draw[line width=0.6pt] (n4) -- (n15);
  \draw[line width=0.6pt] (n23) -- (n28);
  \draw[line width=0.6pt] (n14) -- (n25);
  \draw[line width=0.6pt] (n1) -- (n9);
  \draw[line width=0.6pt] (n2) -- (n8);
  \draw[line width=0.6pt] (n9) -- (n23);
  \draw[line width=0.6pt] (n6) -- (n17);
  \draw[line width=0.6pt] (n12) -- (n21);
  \draw[line width=0.6pt] (n0) -- (n4);
  \draw[line width=0.6pt] (n2) -- (n10);
  \draw[line width=0.6pt] (n19) -- (n26);
  \draw[line width=0.6pt] (n7) -- (n18);
  \draw[line width=0.6pt] (n26) -- (n31);
  \draw[line width=0.6pt] (n3) -- (n11);
  \draw[line width=0.6pt] (n4) -- (n10);
  \draw[line width=0.6pt] (n12) -- (n23);
  \draw[line width=0.6pt] (n8) -- (n19);
  \draw[line width=0.6pt] (n9) -- (n18);
  \draw[line width=0.6pt] (n28) -- (n31);
  \draw[line width=0.6pt] (n15) -- (n24);
  \draw[line width=0.6pt] (n18) -- (n29);
  \draw[line width=0.6pt] (n1) -- (n6);
  \draw[line width=0.6pt] (n19) -- (n30);
  \draw[line width=0.6pt] (n13) -- (n20);
  \draw[line width=0.6pt] (n0) -- (n1);
  \draw[line width=0.6pt] (n5) -- (n15);
  \draw[line width=0.6pt] (n17) -- (n26);
  \draw[line width=0.6pt] (n11) -- (n19);
  \draw[line width=0.6pt] (n13) -- (n22);
  \draw[line width=0.6pt] (n6) -- (n16);
  \draw[line width=0.6pt] (n25) -- (n30);
  \draw[line width=0.6pt] (n16) -- (n27);
  \draw[line width=0.6pt] (n20) -- (n27);
  \draw[line width=0.6pt] (n0) -- (n3);
  \draw[line width=0.6pt] (n8) -- (n16);
  \draw[line width=0.6pt] (n17) -- (n28);
  \draw[line width=0.6pt] (n13) -- (n24);

  % nodes
  \node at (n0) {};
  
  \node at (n1) {};
  \node at (n2) {};
  \node at (n3) {};
  \node at (n4) {};
  \node at (n5) {};
  \node at (n6) {};
  \node at (n7) {};
  \node at (n8) {};
  \node at (n9) {};
  \node at (n10) {};
  \node at (n11) {};
  \node at (n12) {};
  \node at (n13) {};
  \node at (n14) {};
  \node at (n15) {};
  \node at (n16) {};
  \node at (n17) {};
  \node at (n18) {};
  \node at (n19) {};
  \node at (n20) {};
  \node at (n21) {};
  \node at (n22) {};
  \node at (n23) {};
  \node at (n24) {};
  \node at (n25) {};
  \node at (n26) {};
  \node at (n27) {};
  \node at (n28) {};
  \node at (n29) {};
  \node at (n30) {};
  \node at (n31) {};

  % labels with leader lines
  \tikzset{lbl/.style={shape=rectangle, minimum size=0pt, draw=none, fill=none, inner sep=1.5pt, font=\Large}, lead/.style={line width=0.5pt, shorten <=6pt, shorten >=1pt}}
  \node[lbl, anchor=south east] (l1) at (-3.25, 2.05) {\textit{ringless}};
  \node[lbl, anchor=south west, align=left] (l2) at (3.25, 2.05) {\textit{no unnamed}\\\textit{moon}};
  \node[lbl, anchor=south east] (a1) at (-1.55, 2.95) {\textit{trans-Neptunian}};
  \node[lbl, anchor=south west] (a2) at (0.6, 3.75) {\textit{no orbit crossing}};
  \node[lbl, anchor=south west] (a3) at (1.55, 2.95) {\textit{low inclination}};
  \draw[lead] (n1) -- (l1.south east);
  \draw[lead] (n2) -- (l2.south west);
  \draw[lead] (n5) -- (a1.south east);
  \draw[lead] (n3) -- (a2.south west);
  \draw[lead] (n4) -- (a3.south west);

  \node[lbl, anchor=north east] (o5) at (-3.25, -2.05) {Makemake};
  \node[lbl, anchor=north west] (o4) at (3.25, -2.05) {Haumea};
  \node[lbl, anchor=north east] (o3) at (-1.55, -2.95) {Eris};
  \node[lbl, anchor=north west] (o2) at (0.6, -3.75) {Pluto};
  \node[lbl, anchor=north west] (o1) at (1.55, -2.95) {Ceres};
  \draw[lead] (n29) -- (o5.north east);
  \draw[lead] (n30) -- (o4.north west);
  \draw[lead] (n27) -- (o3.north east);
  \draw[lead] (n28) -- (o2.north west);
  \draw[lead] (n26) -- (o1.north west);
\end{tikzpicture}}}
        \global\setlength{\latheight}{\ht\latbox}
        \global\addtolength{\latheight}{\dp\latbox}
        \usebox{\latbox}
    \end{minipage}\hfill
        \begin{minipage}{0.2\textwidth}
        \centering
        \resizebox*{!}{\latheight}{\begingroup
\makeatletter
\def\fca@cxt@tabdef@#1{%
  \def\fca@cxt@tabdef{\hline}%
  \tabcolsep0.5ex\relax%
  \begin{tabular}[#1]{|l||c|c|c@{\hspace{\tabcolsep}\vrule width 1.33pt\hspace{\tabcolsep}}c|c|}%
    \multicolumn{1}{c}{} & \multicolumn{3}{c}{$\K_O$} & \multicolumn{2}{c}{$\K_I$}\\[-1ex]
    \multicolumn{1}{c}{} & \multicolumn{3}{c}{\downbracefill} & \multicolumn{2}{c}{\downbracefill}\\[0.4ex]
    \hline%
}%
\makeatother
\begin{cxt}[b]
    \atr{\small trans-Neptunian}\atr{\small no orbit crossing}\atr{\small low inclination}\atr{\small ringless}\atr{\small no unnamed moon}
    \obj{.xxxx}{Ceres}
    \obj{x.xxx}{Pluto}
    \obj{xx.xx}{Eris}
    \obj{xxx.x}{Haumea}
    \obj{xxxx.}{Makemake}
\end{cxt}%
\endgroup
}
    \end{minipage}\hfill
    \begin{minipage}{0.31\textwidth}
        \centering
        \resizebox*{!}{\latheight}{\begin{tikzpicture}[
  scale=1,
  edge/.style={line width=0.5pt, black},
  outernode/.style={circle, draw=black, fill=white, line width=0.25pt},
  inneredge/.style={line width=0.4pt, black},
  innernode/.style={circle, fill=black, draw=black, line width=0.3pt, inner sep=0pt, minimum size=2.2pt},
]

\coordinate (n0) at (0, 3);
\coordinate (n1) at (-1, 2);
\coordinate (n2) at (0, 2);
\coordinate (n3) at (1, 2);
\coordinate (n4) at (-1, 1);
\coordinate (n5) at (0, 1);
\coordinate (n6) at (1, 1);
\coordinate (n7) at (0, 0);

\draw[edge] (n0) -- (n1);
\draw[edge] (n0) -- (n2);
\draw[edge] (n0) -- (n3);
\draw[edge] (n1) -- (n4);
\draw[edge] (n1) -- (n5);
\draw[edge] (n2) -- (n4);
\draw[edge] (n2) -- (n6);
\draw[edge] (n3) -- (n5);
\draw[edge] (n3) -- (n6);
\draw[edge] (n4) -- (n7);
\draw[edge] (n5) -- (n7);
\draw[edge] (n6) -- (n7);

\foreach \c in {n0, n1, n2, n3, n4, n5, n6, n7} {
  \draw[outernode] (\c) circle (0.35);
  \begin{scope}[shift={(\c)}, scale=0.2]
    \coordinate (\c-b) at (0, -1);
    \coordinate (\c-l) at (-1, 0);
    \coordinate (\c-r) at (1, 0);
    \coordinate (\c-t) at (0, 1);
    \draw[inneredge] (\c-b) -- (\c-l) -- (\c-t) -- (\c-r) -- (\c-b);
    \node[innernode] at (\c-b) {};
    \node[innernode] at (\c-l) {};
    \node[innernode] at (\c-r) {};
    \node[innernode] at (\c-t) {};
  \end{scope}
}

\tikzset{lbl/.style={draw=none, fill=none, inner sep=1pt, font=\footnotesize, align=center}, lead/.style={line width=0.3pt, shorten <=2.5pt, shorten >=1pt}}
% attribute labels
\node[lbl, anchor=base] (l1) at (-0.95, 3.72) {\textit{ringless}};
\node[lbl, anchor=base] (l2) at (1.15, 3.72) {\textit{no unnamed moon}};
\node[lbl, anchor=base east] (a1) at (-1.12, 2.47) {\textit{trans-Neptunian}};
\node[lbl, anchor=base west] (a3) at (1.12, 2.47) {\textit{low inclination}};
\node[lbl, anchor=base east] (a2) at (a3.east |- 0,3.095) {\textit{no orbit crossing}};
\draw[lead] (n0-l) -- (l1);
\draw[lead] (n0-r) -- (l2);
\draw[lead] (n2-t) -- (intersection of n2-t--{$(a2.center)+(0,0.135)$} and a2.south west--a2.south east);
\draw[lead] ($(n1)+(135:0.35)$) -- (a1);
\draw[lead] ($(n3)+(45:0.35)$) -- (a3);
% object labels at their inner nodes
\node[lbl, anchor=base east] (o3) at (-1.5, 0.2) {Eris};
\node[lbl, anchor=base west] (o2) at (0.47, 0.2) {Pluto};
\node[lbl, anchor=base west] (o1) at (1.5, 0.2) {Ceres};
\node[lbl] (o5) at (-0.85, -0.62) {Makemake};
\node[lbl] (o4) at (0.75, -0.62) {Haumea};
\draw[lead] (n4-b) -- (o3);
\draw[lead] (n6-b) -- (o1);
\draw[lead] (n5-b) -- (o2);
\draw[lead] (n7-l) -- (o5);
\draw[lead] (n7-r) -- (o4);
\end{tikzpicture}}
    \end{minipage}
    \caption{From left to right: the concept lattice $\uB(\K) \cong B_5$, its formal context $\K = \K_O | \K_I$ of five dwarf planets, where $\K_O$ describes their orbits and $\K_I$ their companions, and the corresponding nested line diagram with outer lattice $\uB(\K_O) \cong B_3$ and inner lattice $\uB(\K_I) \cong B_2$.}
    \label{fig:b5}
\end{figure*}

Since a single line diagram of a large concept lattice is hard to read, one can look at the data through a few chosen groups of attributes, alone or combined~\cite{Vogt1995}. \emph{Nested line diagrams} visualize concept lattices $\UBB(\K)$ by decomposing them across subcontexts $\K_O | \K_I$ (Fig.~\ref{fig:b5}). Each concept $(A, B)$ is mapped to its factor concepts in $\UBB(\K_O) \times \UBB(\K_I)$ and positioned via $\POS(A, B) = \POS_O(A_O, B_O) + \lambda \cdot \POS_I(A_I, B_I)$, placing a scaled inner diagram $\Gamma_I$ inside each node of an outer diagram $\Gamma_O$. This modularity makes nested line diagrams suitable for interactive visualizations.

%%%%%%%%%%%%%%%%%%%%%%%%%%%%%%%%%%%%%%%%%%%%%%%%%%%%%%%%%%%%%%%%%%%%%%%%%%%%%%%%
\subsection{Scales}
\label{subsec:scales}
%%%%%%%%%%%%%%%%%%%%%%%%%%%%%%%%%%%%%%%%%%%%%%%%%%%%%%%%%%%%%%%%%%%%%%%%%%%%%%%%
Real-world data are rarely binary. A \emph{many-valued context} $\Kmv = (G, M, W, I)$ adds a set $W$ of \emph{values} to the objects and attributes, with a ternary incidence relation $I \subseteq G \times M \times W$ such that each attribute $m \in M$ is a partial map $m: G \to W$ (a data table with one key column). \emph{Conceptual scaling}~\cite{GanterMeasurement1986, GanterFCA2024, GanterScaling1989} interprets the values of each attribute through a formal context, a \emph{conceptual scale}, whose attributes represent distinguishing properties. Choosing scales (\eg, nominal, ordinal, interordinal) is a domain-specific modeling decision\footnote{The full theory of scale-measures can be found in~\cite{Hanika2021, Hanika2022}.}.

Conceptual scaling can also be applied to a one-valued formal context $\K = \GMI$~\cite{GanterScaling1989, Stumme1999}. In this paper, we focus on this case. For an attribute selection $M_i \subseteq M$, the \emph{realized scale} is $\Scl_i(\K) := (G, M_i, I \cap (G \times M_i))$, and the \emph{(conceptual) view}, or \emph{scaled view}, on $\K$ for $M_i$ is its concept lattice $\UBB(\Scl_i(\K))$, drawn as a line diagram $\Gamma_i$. Also, $M_i$ may contain conjunctions $m_1 \wedge \dots \wedge m_k$ of attributes in $M$, held by objects having every conjunct. Every extent of a realized scale is an extent of $\K$, so each realized scale is a scale-measure~\cite{Hanika2022} and each concept of a view matches the concept of $\K$ with the same extent.

The view for $M_1$ is \emph{coarser} than the view for $M_2$, and the latter \emph{finer}, if every attribute in $M_1$ is in $M_2$ or a conjunction of attributes in $M_2$, in particular if $M_1 \subseteq M_2$. Then every extent of the coarser view is an extent of the finer one, so every concept of the coarser view reappears in the finer one with the same extent. Moving to a finer view thus acts as a conceptual zoom-in that adds concepts while keeping every concept already seen, and a coarser view zooms out, so readers can explore a large lattice step by step.

%%%%%%%%%%%%%%%%%%%%%%%%%%%%%%%%%%%%%%%%%%%%%%%%%%%%%%%%%%%%%%%%%%%%%%%%%%%%%%%%
\section{Metrics}
\label{sec:metrics}
\begin{figure*}[t]
\centering
\captionsetup[sub]{format=hangcenter}
\newcounter{metricgroup}
\newcommand{\metricgroup}{\stepcounter{metricgroup}\setcounter{subfigure}{0}}
\renewcommand{\thesubfigure}{\arabic{metricgroup}\alph{subfigure}}
\makeatletter\renewcommand{\p@subfigure}{\thefigure.}\makeatother
\tikzset{
  mfig/.style={x=0.8cm, y=0.8cm, baseline=(current bounding box.south),
    % common footprint so all panels align
    execute at end picture={\path (-1,-0.6) rectangle (1,3.25);}},
  v/.style={circle, fill=black, inner sep=1.2pt},
  e/.style={gray!60, line width=0.6pt},
  hl/.style={line width=1.4pt},
  cross/.style={circle, draw=red, thick, inner sep=2.6pt},
  % shared base drawing of B_3; /bthree/by moves element b vertically
  pics/bthree/.style={code={
    \node[v] (-0)  at ( 0,0) {};
    \node[v] (-a)  at (-1,1) {};
    \node[v] (-b)  at ( 0,\bthreeby) {};
    \node[v] (-c)  at ( 1,1) {};
    \node[v] (-ab) at (-1,2) {};
    \node[v] (-ac) at ( 0,2) {};
    \node[v] (-bc) at ( 1,2) {};
    \node[v] (-1)  at ( 0,3) {};
    \foreach \s/\t in {0/a,0/b,0/c,a/ab,a/ac,b/ab,b/bc,c/ac,c/bc,ab/1,ac/1,bc/1}
      \draw[e] (-\s) -- (-\t);
  }},
}
\pgfkeys{/bthree/.cd, by/.store in=\bthreeby, by=1}
% empty panel (same size as a drawing): \metricpanel{<caption>}{<label>}
\newcommand{\metricpanel}[2]{%
  \begin{subfigure}[t]{0.135\textwidth}\centering
    \begin{tikzpicture}[mfig] \path (-1,0) rectangle (1,3); \end{tikzpicture}
    \caption{#1}\label{#2}
  \end{subfigure}}

%% ---------- row 1 ----------
\metricgroup %% Edge Crossings
\begin{subfigure}[t]{0.135\textwidth}\centering
  \begin{tikzpicture}[mfig]
    \pic (A) {bthree};
    % comparable pair: all four endpoints on one chain (X_comp)
    \draw[hl, green!55!black] (A-0) -- (A-a)   (A-ab) -- (A-1)
      node[midway, sloped, above=1pt, font=\scriptsize, text=green!45!black] {$\XX_{\text{comp}}$};
    % adjacent pair: shared endpoint (X_deg)
    \draw[hl, blue!70!black]  (A-c) -- (A-bc)  (A-bc) -- (A-1)
      node[midway, sloped, above=1pt, font=\scriptsize, text=blue!70!black] {$\XX_{\text{deg}}$};
    \node[cross] at (-0.5,1.5) {};
    \node[cross] at ( 0.5,1.5) {};
  \end{tikzpicture}
  \caption{Edge crossings}\label{fig:m-ec}
\end{subfigure}\hfill
\begin{subfigure}[t]{0.135\textwidth}\centering
  \begin{tikzpicture}[mfig]
    \pic (A) {bthree};
    % both crossings are right angles
    \coordinate (X1) at (intersection of A-a--A-ac and A-b--A-ab);
    \coordinate (X2) at (intersection of A-b--A-bc and A-c--A-ac);
    \pic[draw=red, thick, angle radius=0.2cm] {angle = A-ac--X1--A-ab};
    \pic[draw=red, thick, angle radius=0.2cm] {angle = A-bc--X2--A-ac};
    \node[font=\scriptsize, text=red, above=0.2cm] at (X1) {$\alpha(x_1)$};
    \node[font=\scriptsize, text=red, above=0.2cm] at (X2) {$\alpha(x_2)$};
  \end{tikzpicture}
  \caption{Crossing angle}\label{fig:m-ca}
\end{subfigure}\hfill
\metricgroup %% Layering
\begin{subfigure}[t]{0.135\textwidth}\centering
  \begin{tikzpicture}[mfig]
    % N_5 with ranks rho = 0,2,4,6 on the long chain and rho(c) = 3;
    % c is drawn at the height of b (rank 4) instead of rank 3
    \node[v] (0) at ( 0,0)   {};
    \node[v] (a) at (-1,1)   {};
    \node[v] (b) at (-1,2)   {};
    \node[v] (1) at ( 0,3)   {};
    \node[v, red] (c) at ( 1,2) {};
    \foreach \s/\t in {0/a,a/b,b/1,0/c,c/1}
      \draw[e] (\s) -- (\t);
    % ideal position of c at rank 3
    \node[circle, draw=red, fill=white, inner sep=1.4pt] (c') at (1.5,1.5) {};
    \draw[red!50, dashed] (0) -- (c');
    \draw[red, dotted, thick] (b) -- (c);
    \draw[red, -{Stealth[length=3pt]}, thick, shorten <=1pt, shorten >=1pt] (c) -- (c')
      node[midway, above right=-1pt, font=\scriptsize, text=red] {$3$};
    \foreach \n/\r in {0/0,a/2,b/4,1/6}
      \node[font=\scriptsize, left=1pt] at (\n) {$\r$};
  \end{tikzpicture}
  \caption{Layer consistency}\label{fig:m-lc}
\end{subfigure}\hfill
\begin{subfigure}[t]{0.135\textwidth}\centering
  \begin{tikzpicture}[mfig]
    % two 4-chains, mirrored: V^- = {a,b} (blue), V^+ = {c,d} (orange);
    % bottom lies on the axis (green)
    \draw[gray, dashed] (0,-0.6) -- (0,3.25);
    \node[v, green!55!black] (0) at ( 0,0)   {};
    \node[v, blue!70!black] (a) at (-1,1)   {};
    \node[v, blue!70!black] (b) at (-1,2)   {};
    \node[v, orange!90!black] (c) at ( 1,1) {};
    \node[v, orange!90!black] (d) at ( 1,2) {};
    \node[v] (1) at ( 0,3)   {};
    \foreach \s/\t in {0/a,a/b,b/1,0/c,c/d,d/1}
      \draw[e] (\s) -- (\t);
    \foreach \n/\y in {a/1,b/2}
      \draw[blue!70!black, -{Stealth[length=3pt]}, thick, shorten >=2pt] (0,\y) -- (\n);
    \foreach \n/\y in {c/1,d/2}
      \draw[orange!90!black, -{Stealth[length=3pt]}, thick, shorten >=2pt] (0,\y) -- (\n);
    \node[font=\scriptsize, text=blue!70!black] at (-0.5,1.5) {$V^-$};
    \node[font=\scriptsize, text=orange!90!black] at (0.5,1.5) {$V^+$};
    \node[font=\scriptsize, text=green!55!black, anchor=west] at (0.3,0.02) {$\delta(\bot)=0$};
    % balance bars: cumulative offsets sum |delta(v)| per side (scaled by 1/2)
    \draw[blue!70!black, line width=3pt] (0,-0.45) -- (-1,-0.45)
      node[left=1pt, font=\scriptsize] {$2$};
    \draw[orange!90!black, line width=3pt] (0,-0.45) -- (1,-0.45)
      node[right=1pt, font=\scriptsize] {$2$};
  \end{tikzpicture}
  \caption{Symmetry}\label{fig:m-sy}
\end{subfigure}\hfill
\metricgroup %% Slopes
\begin{subfigure}[t]{0.135\textwidth}\centering
  \begin{tikzpicture}[mfig]
    % B_3 with b raised to y = 1.4: the edges b -- ab (149 deg) and
    % b -- bc (31 deg) add two directions to the canonical 45/90/135 deg
    \pgfkeys{/bthree/by=1.4}
    \pic (A) {bthree};
    \draw[hl, blue!70!black]   (A-0) -- (A-c)  (A-a) -- (A-ac)  (A-ab) -- (A-1);
    \draw[hl, orange!90!black] (A-0) -- (A-a)  (A-c) -- (A-ac)  (A-bc) -- (A-1);
    \draw[hl, green!55!black]  (A-0) -- (A-b)  (A-a) -- (A-ab)  (A-c) -- (A-bc);
    \draw[hl, red]             (A-b) -- (A-ab);
    \draw[hl, violet]          (A-b) -- (A-bc);
    \foreach \n in {0,a,b,c,ab,ac,bc,1} \node[v] at (A-\n) {};
    \node[font=\scriptsize, anchor=south] at (0,-0.6) {$k=5,\ k_{\min}=3$};
  \end{tikzpicture}
  \caption{Slope economy}\label{fig:m-se}
\end{subfigure}\hfill
\begin{subfigure}[t]{0.135\textwidth}\centering
  \begin{tikzpicture}[mfig]
    % same drawing: 0 -- a transposes up to c -- ac (parallel, blue)
    % and to b -- ab (not parallel, red)
    \pgfkeys{/bthree/by=1.4}
    \fill[blue!70!black, opacity=0.15] (-1,1) -- (0,0) -- (1,1) -- (0,2) -- cycle;
    \fill[red, opacity=0.15] (-1,1) -- (0,0) -- (0,1.4) -- (-1,2) -- cycle;
    \pic (A) {bthree};
    \draw[hl, blue!70!black]  (A-c) -- (A-ac);
    \draw[hl, red]            (A-b) -- (A-ab);
    \draw[hl]                 (A-0) -- (A-a);
    \foreach \n in {0,a,b,c,ab,ac,bc,1} \node[v] at (A-\n) {};
    % cover p < q and its two transposes p' < q'
    \node[font=\scriptsize, below=1pt]                   at (A-0)  {$p$};
    \node[font=\scriptsize, left=1pt]                    at (A-a)  {$q$};
    \node[font=\scriptsize, text=blue!70!black, below=1pt] at (A-c)  {$p'$};
    \node[font=\scriptsize, text=blue!70!black, above right=0pt] at (A-ac) {$q'$};
    \node[font=\scriptsize, text=red, below left=0pt]   at (A-b)  {$p'$};
    \node[font=\scriptsize, text=red, left=1pt]          at (A-ab) {$q'$};
  \end{tikzpicture}
  \caption{Slope parallelism}\label{fig:m-sp}
\end{subfigure}\hfill
% wider slot: this lattice is wider than the others
\begin{subfigure}[t]{0.165\textwidth}\centering
  \begin{tikzpicture}[mfig]
    % 9-element lattice (coordinates scaled by 1.2); node 1 is doubly
    % irreducible and its lower edge 7 -- 1 is the flattest (slope 1/2)
    \node[v] (0) at (-0.75,3)   {};
    \node[v] (1) at ( 1.75,1.5) {};
    \node[v] (2) at (-1.75,2)   {};
    \node[v] (3) at ( 0.25,2)   {};
    \node[v] (4) at (-0.75,2)   {};
    \node[v] (5) at (-1.75,1)   {};
    \node[v] (6) at ( 0.25,1)   {};
    \node[v] (7) at (-0.25,0.5) {};
    \node[v] (8) at (-0.75,0)   {};
    \foreach \s/\t in {0/4,0/3,0/1,0/2,1/7,2/5,3/6,4/6,4/5,5/8,6/7,7/8}
      \draw[e] (\s) -- (\t);
    % flattest edge and its angle to the horizontal
    \draw[hl, red] (7) -- (1);
    \draw[red, dotted, thick] (7) -- ++(1.2,0) coordinate (h);
    \pic[draw=red, thick, angle radius=0.7cm] {angle = h--7--1};
    \node[font=\scriptsize, text=red, anchor=north] at ($(7)+(0.6,-0.05)$) {$\theta_{\min}$};
  \end{tikzpicture}
  \caption{Verticality}\label{fig:m-fe}
\end{subfigure}

\medskip
%% ---------- row 2 ----------
\begin{subfigure}[t]{0.135\textwidth}\centering
  \begin{tikzpicture}[mfig]
    % slightly irregular hexagon: three direction clusters, approx. 45 deg
    % (blue), approx. 135 deg (orange) and approx. 90 deg (green), with small
    % variations in angle and length
    \node[v] (0) at ( 0,0)      {};
    \node[v] (a) at (-0.88,0.79) {};
    \node[v] (b) at (-0.94,2.11) {};
    \node[v] (1) at ( 0,3)      {};
    \node[v] (c) at ( 1.11,1.22) {};
    \node[v] (d) at ( 1.19,2.02) {};
    \draw[hl, blue!70!black]   (b) -- (1)  (0) -- (c);
    \draw[hl, orange!90!black] (0) -- (a)  (d) -- (1);
    \draw[hl, green!55!black]  (a) -- (b)  (c) -- (d);
    \foreach \n in {0,a,b,1,c,d} \node[v] at (\n) {};
    % fan: every edge redrawn from one origin with its direction and
    % 0.5 x its length, exposing the slight spread within each cluster
    \coordinate (o) at (0.15,0.95);
    \foreach \ang/\len/\col in {43.4/0.65/blue!70!black,
                               47.7/0.82/blue!70!black,
                               138.1/0.59/orange!90!black,
                               140.5/0.77/orange!90!black,
                               92.6/0.66/green!55!black,
                               84.3/0.40/green!55!black}
      \draw[\col, line width=0.5pt] (o) -- ++(\ang:\len);
    \fill (o) circle (0.8pt);
    \node[font=\tiny, text=blue!70!black, anchor=south]        at ($(o)+(47:0.82)$)  {$E_1$};
    \node[font=\tiny, text=orange!90!black, anchor=south]      at ($(o)+(140:0.77)$) {$E_2$};
    \node[font=\tiny, text=green!55!black, anchor=south]       at ($(o)+(90:0.66)$)  {$E_3$};
  \end{tikzpicture}
  \caption{Edge-length harmony}\label{fig:m-eh}
\end{subfigure}\hfill
\begin{subfigure}[t]{0.135\textwidth}\centering
  \begin{tikzpicture}[mfig]
    % 9-element lattice (coordinates scaled by 1.2); only the edge 2 -- 3
    % leaves the canonical slopes (63.4 deg, nearest arctan(3/2))
    \node[v] (0) at (-0.375,3)    {};
    \node[v] (1) at (-1.125,2.25) {};
    \node[v] (2) at ( 0.375,2.25) {};
    \node[v] (3) at ( 1.125,0.75) {};
    \node[v] (4) at (-0.375,2.25) {};
    \node[v] (5) at (-1.125,1.5)  {};
    \node[v] (6) at ( 0.375,1.5)  {};
    \node[v] (7) at (-0.375,0.75) {};
    \node[v] (8) at ( 0.375,0)    {};
    \foreach \s/\t in {0/4,0/2,0/1,1/5,2/6,3/8,4/6,4/5,5/7,6/7,7/8}
      \draw[e] (\s) -- (\t);
    % non-canonical edge and its nearest canonical slope
    \draw[hl, red] (3) -- (2);
    \draw[red, dotted, thick] (2) -- ++(-56.31:1.3) coordinate (g);
    \pic[draw=red, thick, angle radius=0.9cm] {angle = 3--2--g};
    \node[font=\scriptsize, text=red, anchor=west] at (g) {$\theta^*$};
    \foreach \n in {2,3} \node[v] at (\n) {};
  \end{tikzpicture}
  \caption{Slope conformance}\label{fig:m-sc}
\end{subfigure}\hfill
\begin{subfigure}[t]{0.135\textwidth}\centering
  \begin{tikzpicture}[mfig]
    % part of a lattice: v with upper covers u1, u2 and lower covers l1, l2, l3;
    % each upper direction is matched with its straightest lower one
    \node[v] (v)  at ( 0,1.5)    {};
    \node[v] (u1) at (-1.2,2.7)  {};
    \node[v] (u2) at ( 0.36,2.7) {};
    \node[v] (l1) at ( 1.2,0.3)  {};
    \node[v] (l2) at ( 0,0.3)    {};
    \node[v, gray!40] (l3) at (-1.2,0.3) {};
    \draw[gray!30, line width=0.6pt] (v) -- (l3);
    % exact match: u1 -- v -- l1 is straight (180 deg)
    \draw[hl, green!55!black] (u1) -- (v) -- (l1);
    % best match for u2 is l2 (163.3 deg); dotted: straight continuation
    \draw[hl, red] (u2) -- (v) -- (l2);
    \draw[red, dotted, thick] (v) -- ($(v)!-0.9!(u2)$) coordinate (x);
    \pic[draw=red, thick, angle radius=0.6cm] {angle = x--v--l2};
    \foreach \n in {v,u1,u2,l1,l2} \node[v] at (\n) {};
    \node[font=\scriptsize, anchor=east] at ($(v)+(-0.08,0)$) {$v$};
  \end{tikzpicture}
  \caption{Chain linearity}\label{fig:m-cl}
\end{subfigure}\hfill
\metricgroup %% Visual Clearance
\begin{subfigure}[t]{0.135\textwidth}\centering
  \begin{tikzpicture}[mfig]
    % 9-element lattice (coordinates scaled by 1.2); node 2 lies close to
    % the non-incident edge 0 -- 1
    \node[v] (0) at (-0.375,3)    {};
    \node[v] (1) at ( 1.125,1.875) {};
    \node[v] (2) at ( 0.375,2.25) {};
    \node[v] (3) at (-1.125,2.25) {};
    \node[v] (4) at (-0.375,2.25) {};
    \node[v] (5) at ( 0.375,1.5)  {};
    \node[v] (6) at (-1.125,1.5)  {};
    \node[v] (7) at (-0.375,0.75) {};
    \node[v] (8) at (-0.375,0)    {};
    \foreach \s/\t in {0/4,0/3,0/2,0/1,1/8,2/5,3/6,4/6,4/5,5/7,6/7,7/8}
      \draw[e] (\s) -- (\t);
    \draw[red, very thick] (2) -- ($(0)!(2)!(1)$);
    \node[font=\tiny, text=red, anchor=north west] at ($(2)+(0.02,-0.04)$) {$d_{\NE}$};
    \node[v, red] at (2) {};
  \end{tikzpicture}
  \caption{Node--edge conflict}\label{fig:m-ne}
\end{subfigure}\hfill
\begin{subfigure}[t]{0.135\textwidth}\centering
  \begin{tikzpicture}[mfig]
    % 9-element lattice (coordinates scaled by 1.2); nodes 4 and 5 are close
    \node[v] (0) at ( 0,3)       {};
    \node[v] (1) at ( 0.75,2.25) {};
    \node[v] (2) at (-0.75,2.25) {};
    \node[v] (3) at ( 0,2.25)    {};
    \node[v] (4) at ( 0.375,1.5) {};
    \node[v] (5) at ( 0.75,1.5)  {};
    \node[v] (6) at (-0.75,1.5)  {};
    \node[v] (7) at ( 0,0.75)    {};
    \node[v] (8) at ( 0.375,0)   {};
    \foreach \s/\t in {0/3,0/2,0/1,1/5,2/6,3/6,3/5,3/4,4/8,5/7,6/7,7/8}
      \draw[e] (\s) -- (\t);
    \draw[red, very thick] (4) -- (5);
    \node[font=\tiny, text=red, anchor=west] at ($(5)+(0.05,0)$) {$d_{\NN}$};
    \node[v, red] at (4) {};
    \node[v, red] at (5) {};
  \end{tikzpicture}
  \caption{Node--node conflict}\label{fig:m-nn}
\end{subfigure}\hfill
\begin{subfigure}[t]{0.135\textwidth}\centering
  \begin{tikzpicture}[mfig]
    % 9-element lattice (coordinates scaled by 1.2); the incident edges
    % 0 -- 2 and 0 -- 1 enclose only 8.1 deg
    \node[v] (0) at (-0.375,3)     {};
    \node[v] (1) at ( 1.125,1.875) {};
    \node[v] (2) at ( 0.375,2.25)  {};
    \node[v] (3) at (-1.125,2.25)  {};
    \node[v] (4) at (-0.375,2.25)  {};
    \node[v] (5) at ( 0.375,1.5)   {};
    \node[v] (6) at (-1.125,1.5)   {};
    \node[v] (7) at (-0.375,0.75)  {};
    \node[v] (8) at (-0.375,0)     {};
    \foreach \s/\t in {0/4,0/3,1/8,2/5,3/6,4/6,4/5,5/7,6/7,7/8}
      \draw[e] (\s) -- (\t);
    \draw[hl, red] (2) -- (0) -- (1);
    \pic[draw=red, thick, angle radius=0.7cm] {angle = 2--0--1};
    \node[font=\scriptsize, text=red] at ($(0)+(-62:0.8)$) {$\alpha_v$};
    \foreach \n in {0,1,2} \node[v] at (\n) {};
  \end{tikzpicture}
  \caption{Edge--edge conflict}\label{fig:m-ee}
\end{subfigure}\hfill
\begin{subfigure}[t]{0.135\textwidth}\centering
  \begin{tikzpicture}[mfig]
    % N_5: the largest uniform node radius R* = d(a,b)/2 = 0.5 is limited
    % by the adjacent chain elements a and b
    \foreach \p in {(0,0),(-1,1),(-1,2),(0,3),(1,1.5)}
      \fill[blue!12] \p circle (0.5);
    \node[v] (0) at ( 0,0)     {};
    \node[v] (a) at (-1,1)     {};
    \node[v] (b) at (-1,2)     {};
    \node[v] (1) at ( 0,3)     {};
    \node[v] (c) at ( 1,1.5)   {};
    \foreach \s/\t in {0/a,a/b,b/1,0/c,c/1}
      \draw[e] (\s) -- (\t);
    \draw[blue!70!black, thick] (a) -- ++(0.5,0)
      node[anchor=south west, inner sep=1pt, font=\tiny] {$R^*$};
    \foreach \n in {0,a,b,1,c} \node[v] at (\n) {};
  \end{tikzpicture}
  \caption{Nested suitability}\label{fig:m-ns}
\end{subfigure}

\caption{Quality metrics on small example lattices.}
\label{fig:metrics}
\end{figure*}
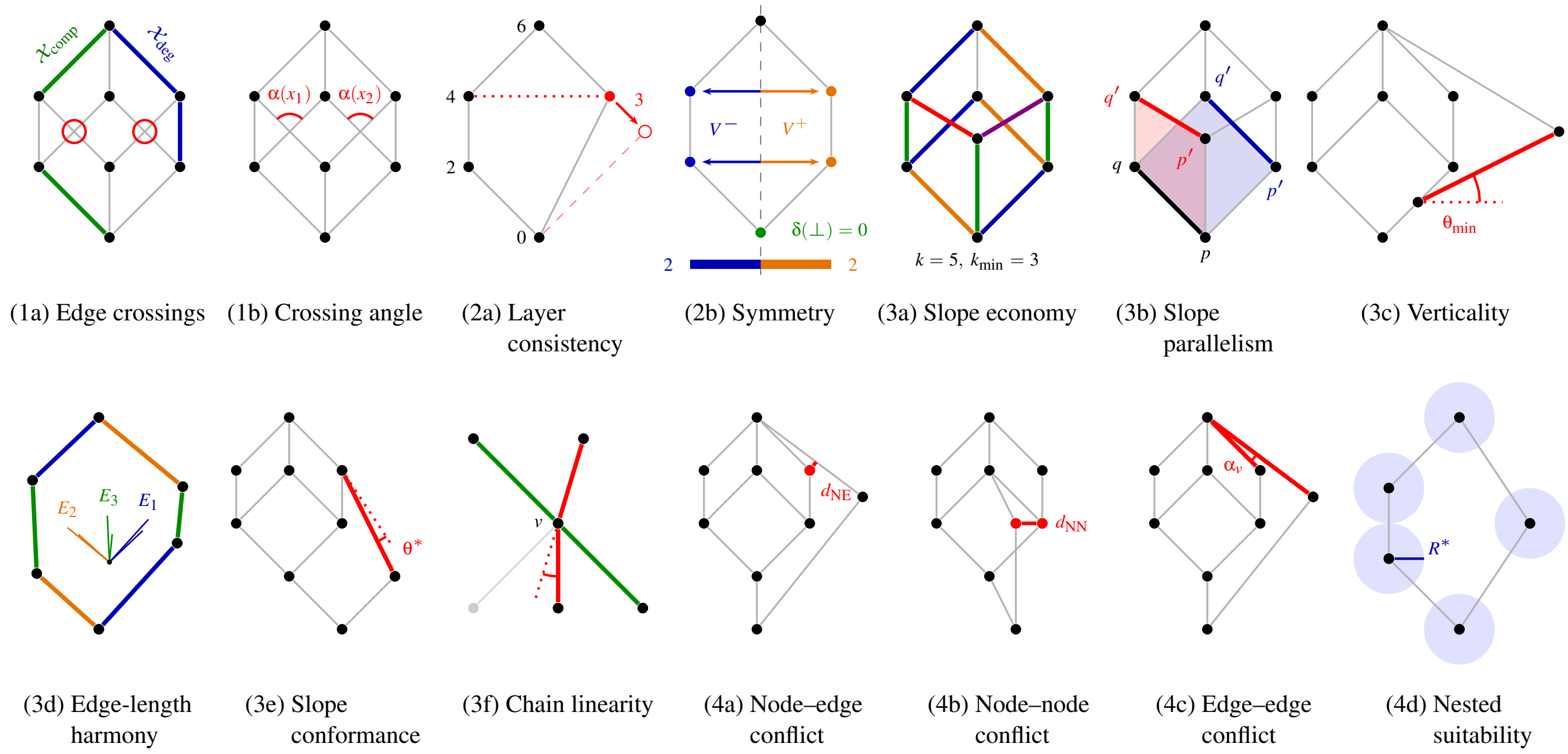

%%%%%%%%%%%%%%%%%%%%%%%%%%%%%%%%%%%%%%%%%%%%%%%%%%%%%%%%%%%%%%%%%%%%%%%%%%%%%%%%
While general graph layout metrics prioritize uniform node placement~\cite{Mooney2025}, they fail to capture the lattice-specific structural constraints and visual conventions~\cite{NOHRE2026109734, NoehreDimFlux}. Lattices rely heavily on soft aesthetic conditions, such as preserving symmetries and parallelograms~\cite{Wille1989}. Basic indicators like edge crossings adapt easily, but evaluating lattice drawing quality requires a suitable set of metrics aligned with the domain-specific soft conditions: minimizing edge crossings, maintaining layer consistency, minimizing the number of distinct edge slopes, ensuring visual clearance between nodes and edges, and placing as many chains as possible on straight lines. We therefore propose a comprehensive set of 14 metrics, grouped into four families, to evaluate the quality of lattice drawings. Each metric is normalized to the range $[0, 1]$, where $1$ is optimal. The metrics are independent of the drawing scale, computed directly from the line diagram $\Gamma$, implemented in the library \emph{ConceptFlow}~\cite{ConceptFlow}, and visualized in Figure~\ref{fig:metrics}. The following sections provide detailed definitions of each metric. 

%%%%%%%%%%%%%%%%%%%%%%%%%%%%%%%%%%%%%%%%%%%%%%%%%%%%%%%%%%%%%%%%%%%%%%%%%%%%%%%%
\subsection{Edge Crossings}
\label{subsec:edge_crossings}
%%%%%%%%%%%%%%%%%%%%%%%%%%%%%%%%%%%%%%%%%%%%%%%%%%%%%%%%%%%%%%%%%%%%%%%%%%%%%%%%
Minimizing edge crossings is widely considered the most effective way to eliminate visual clutter and ensure graph readability~\cite{Purchase1997, Ware2002}. Following the approach introduced for arbitrary graphs by Purchase~\cite{Purchase2002}, the \textbf{edge crossing score} $\EC(\Gamma)$ of a line diagram~$\Gamma$ measures the number of edge crossings relative to the number of potential crossings:
\[
\EC(\Gamma) = 1 - 
\begin{cases} 
    \frac{|\XX(\Gamma)|}{\XX_{\max}} & \text{if } \XX_{\max} > 0 \enspace, \\ 
    0 & \text{otherwise} \enspace. 
\end{cases}
\]
The original upper bound $\XX_{\max} = \binom{|E|}{2} - \XX_{\text{deg}}$ excludes edges sharing an endpoint via $\XX_{\text{deg}} = \sum_{v \in V} \binom{\deg(v)}{2}$. For lattice drawings, however, order constraints prevent even more edges from ever crossing in a valid layout. We therefore tighten the bound to $\XX_{\max} = \binom{|E|}{2} - \XX_{\text{deg}} - \XX_{\text{comp}}$, where $\XX_{\text{comp}}$ further excludes pairs of edges whose endpoints are all comparable in $L$ (Fig.~\ref{fig:m-ec}).

Beyond simply minimizing the number of crossings, the readability of any remaining crossings depends heavily on how clearly the edges intersect. To capture this, the average \textbf{crossing angle score} $\CA(\Gamma)_{\text{avg}}$~\cite{Mooney2025} measures the average deviation of edge crossings from the ideal $90^{\circ}$, as right-angle crossings are considered the most readable~\cite{Huang2014}:
\[
\CA(\Gamma)_{\text{avg}} = 
\begin{cases} 
    1 -  \dfrac{1}{|\XX(\Gamma)|} \displaystyle \sum_{x \in \XX(\Gamma)} \frac{|90^{\circ} - \alpha(x)|}{90^{\circ}} & \text{if } \XX(\Gamma) \neq \emptyset \enspace, \\[8pt]
    1 & \text{otherwise} \enspace,
\end{cases}
\]
where $\alpha(x)$ is the acute angle between crossing edges $e_1$ and $e_2$. In addition to the average score, we track the minimum crossing angle $\CA(\Gamma)_{\min} = 1 - \max_{x \in \XX(\Gamma)} \frac{|90^{\circ} - \alpha(x)|}{90^{\circ}}$, which directly penalizes single sharp-angled intersections (Fig.~\ref{fig:m-ca}).

%%%%%%%%%%%%%%%%%%%%%%%%%%%%%%%%%%%%%%%%%%%%%%%%%%%%%%%%%%%%%%%%%%%%%%%%%%%%%%%%
\subsection{Layering}
\label{subsec:layering}
%%%%%%%%%%%%%%%%%%%%%%%%%%%%%%%%%%%%%%%%%%%%%%%%%%%%%%%%%%%%%%%%%%%%%%%%%%%%%%%%
Equally important to the global diagram structure is how nodes are organized into layers. We measure how well the $y$-coordinates match the Freese rank $\rho(v) = \mathrm{height}(v) - \mathrm{depth}(v) + M_{\max}$~\cite{freese2004automated}. The \textbf{layer consistency score} $\LC(\Gamma)$ is the squared Pearson correlation between $\rho(v)$ and $\POS(v)_y$ for all $v \in V$: 
\[
\LC(\Gamma) = r(\pmb{\rho}, \pmb{\POS_y})^2 \enspace.
\]
$\LC = 1$ means that same-ranked nodes share one $y$-coordinate and distinct ranks are spaced proportionally (Fig.~\ref{fig:m-lc}).

A well-drawn diagram should also ensure a balanced node distribution across the horizontal space. For each node $v \in V$, let $\delta(v) = \POS(v)_x - \POS(\top)_x$ denote its horizontal offset relative to the top node, partitioning $V$ into left $V^-$ and right $V^+$ subsets. The \textbf{symmetry score} $\SY(\Gamma)$, with mean edge length $\bar\ell$, is defined as:
\[
\SY(\Gamma) = (1 - \Delta_V) \cdot (1 - \Delta_O) \cdot \left( 1 - \min \left( 1, \dfrac{|\delta(\bot)|}{\bar\ell} \right) \right) \enspace,
\]
where $\Delta_V = \frac{||V^-| - |V^+||}{|V|}$ measures node count asymmetry and $\Delta_O = \frac{|\sum_{v \in V^-} |\delta(v)| - \sum_{v \in V^+} |\delta(v)||}{\sum_{v \in V} |\delta(v)|}$ the cumulative offset (Fig.~\ref{fig:m-sy}).

%%%%%%%%%%%%%%%%%%%%%%%%%%%%%%%%%%%%%%%%%%%%%%%%%%%%%%%%%%%%%%%%%%%%%%%%%%%%%%%%
\subsection{Slopes}
\label{subsec:slopes}
%%%%%%%%%%%%%%%%%%%%%%%%%%%%%%%%%%%%%%%%%%%%%%%%%%%%%%%%%%%%%%%%%%%%%%%%%%%%%%%%
The \textbf{slope economy score} $\SE(\Gamma)$ measures how efficiently a drawing uses edge directions. To this end, we consider the directions $\phi(e) \in [0^\circ, 180^\circ]$ of all edges $e \in E$. Complete-linkage clustering with a threshold of $\varepsilon = 1^\circ$ identifies the $k$ distinct directions, reflecting repeated slopes of ideal lattice drawings~\cite{Czyzowicz1990}. The score compares $k$ with the minimum required number of directions $k_{\min}$:
\[
\SE(\Gamma) = \min \left( 1, \frac{k_{\min}}{k} \right) \enspace,
\]
where $k_{\min} = \max_{v \in V} \max(\deg^{\uparrow}(v), \deg^{\downarrow}(v))$, since incoming and outgoing edges at each node must have pairwise distinct directions within each group to avoid overlapping edges (Fig.~\ref{fig:m-se}).

While slope economy measures the number of distinct edge directions, the \textbf{slope parallelism score} $\SP(\Gamma)$ measures how consistently they are used, revealing parallelograms that make lattice diagrams more readable (Fig.~\ref{fig:m-sp}). We generalize this by considering transposed edges. A cover $p \prec q$ \emph{transposes up} to $p' \prec q'$ if $q \wedge p' = p$ and $q \vee p' = q'$~\cite{Graetzer2011}. Let $T(L)$ denote the set of all transposed edge pairs. The score is then defined as
\[
\SP(\Gamma) =
\begin{cases}
\dfrac{|\{(e,f) \in T(L) \colon |\phi(e)-\phi(f)| \leq \varepsilon\}|}{|T(L)|}
& \text{if } T(L) \neq \emptyset \enspace, \\[8pt]
1 & \text{otherwise} \enspace.
\end{cases}
\]

Moreover, individual edge slopes can directly affect readability. Because $p \prec q$ implies $\POS(p)_y < \POS(q)_y$, near-horizontal edges compromise the clarity of the order relation. We therefore define the \textbf{verticality score} $\FE(\Gamma)$ using the flattest edge:
\[
\FE(\Gamma) = 
\begin{cases} 
    \sin(2 \cdot \theta_{\min}(\Gamma)) & \text{if } \theta_{\min}(\Gamma) < 45^\circ \enspace, \\
    1 & \text{otherwise} \enspace, 
\end{cases}
\]
where $\theta_{\min}(\Gamma) = \min_{e \in E} \theta(e)$ and $\theta(e) \in [0^\circ, 90^\circ]$ is the unsigned angle between edge $e \in E$ and the horizontal. The score thus smoothly penalizes drawings with edges flatter than $45^\circ$ (Fig.~\ref{fig:m-fe}).

Readability also benefits from edge-length uniformity~\cite{Mooney2025}. However, in a lattice drawing, edge lengths naturally vary with their slopes. We define the \textbf{edge-length harmony score} $\EH(\Gamma)$ by restricting comparisons to edges of similar orientation, grouped into angular clusters $E_1, \ldots, E_k$:
\[
\EH(\Gamma) = \sum_{i = 1}^{k} \frac{|E_i|}{|E|} \left( 1 - \min (1, c_i) \right) \enspace,
\]
where $c_i = \sigma_i / \mu_i$ is the relative standard deviation of edge lengths within cluster $E_i$. The score reaches $1$ when edges sharing a direction have identical lengths and drops to $0$ as length variation grows, with group sizes weighting each direction's impact (Fig.~\ref{fig:m-eh}).

In addition to global slope consistency, readability also depends on drawing edges at canonical angles. We quantify the alignment with standard orientations $\Theta = \{ \arctan\tfrac{4}{5}, 45^\circ, \arctan\tfrac{3}{2}, 90^\circ\ \}$ via the \textbf{slope conformance score}:
\[
\SC(\Gamma) = 1 - \frac{1}{|E|} \sum_{e \in E} \frac{\min_{\theta^* \in \Theta} |\theta(e) - \theta^*|}{\delta_{\max}} \enspace,
\]
where $\theta(e) \in [0^\circ, 90^\circ]$ is the unsigned angle of $e$ to the horizontal and $\delta_{\max} = \arctan\tfrac{4}{5}$ is the maximum deviation (Fig.~\ref{fig:m-sc}).

While the previous metrics evaluate edges in isolation, the \textbf{chain linearity score} $\CL(\Gamma)$ measures the alignment of chain triples. For each inner node $v \in \mathring{V} = V \setminus \{ \top, \bot \}$, let $P_v$ be the incoming and $S_v$ the outgoing edge directions in the covering relation $\prec$. Because a degree mismatch makes it impossible to draw all triples on straight lines, we match each direction in the smaller set $\Phi_v$ with its straightest counterpart in the larger set $\Psi_v$:
\[
\CL(\Gamma) = \frac{1}{\sum_{v \in \mathring{V}} |\Phi_v|} \sum_{v \in \mathring{V}} \sum_{d \in \Phi_v\vphantom{\mathring{V}}} \frac{\max_{d' \in \Psi_v} \angle(d, d')}{180^\circ} \enspace,
\]
where $\angle(d, d') \in (0^\circ, 180^\circ]$ is the interior angle between vectors, reaching $180^\circ$ for perfect collinearity (Fig.~\ref{fig:m-cl}).

%%%%%%%%%%%%%%%%%%%%%%%%%%%%%%%%%%%%%%%%%%%%%%%%%%%%%%%%%%%%%%%%%%%%%%%%%%%%%%%%
\subsection{Visual Clearance}
\label{subsec:visual_clearance}
%%%%%%%%%%%%%%%%%%%%%%%%%%%%%%%%%%%%%%%%%%%%%%%%%%%%%%%%%%%%%%%%%%%%%%%%%%%%%%%%
Beyond global layout and edge slopes, readability requires spatial separation, which we measure relative to $\bar\ell$. We apply a quadratic score $\varphi_{\tau,f}(d) = 1 - \min(1, \max(0, \frac{\tau - d}{\tau - f}))^2$, yielding 0 at floor $f$ and 1 at threshold $\tau = \frac{1}{2}\bar\ell$. For each clearance metric, we report the mean and minimum over conflicting pairs.

A node too close to a non-incident edge can be misread as lying on it. For each node $v \in V$, let $E_{\setminus v}$ be its set of non-incident edges, and let $d_{\NE}(v, e)$ be the conflict distance from $v$ to edge segment $e \in E_{\setminus v}$, measured perpendicular to $e$ if $v$ projects onto it, and to the closer endpoint otherwise~\cite{GanterConflict2004}. The \textbf{node--edge conflict score} $\NE(\Gamma)$ evaluates each node against its nearest non-incident edge:
\[
\NE(\Gamma) = \frac{1}{|V_E|} \sum_{v \in V_E} \varphi_{\tau, 0} \left(\min_{e \in E_{\setminus v}} d_{\NE}(v, e)\right) \enspace,
\]
where $V_E$ contains all nodes with a non-incident edge (Fig.~\ref{fig:m-ne}).

Similarly, nodes must maintain clearance from each other, as a drawing becomes unreadable when nodes are placed too close. For each node $v \in V$, let $d_{\NN}(v) = \min_{u \in V \setminus \{v\}} |\POS(v) - \POS(u)|$ be the distance to its nearest neighbor. The \textbf{node--node conflict score} $\NN(\Gamma)$ evaluates each node against its nearest neighbor (Fig.~\ref{fig:m-nn}):
\[
\NN(\Gamma) = \frac{1}{|V|} \sum_{v \in V} \varphi_{\tau, 0}\left(d_{\NN}(v)\right) \enspace.
\]

The remaining combination, the \textbf{edge--edge conflict score} $\EE(\Gamma)$, penalizes pairs of incident edges with nearly identical slopes. For each node $v \in V_2 = \{ v \in V \colon \deg(v) \geq 2 \}$, let $\alpha_v$ be the minimum angle between its incident edges:
\[
\EE(\Gamma) = \frac{1}{|V_2|} \sum_{v \in V_2} g_v \quad \text{with} \quad g_v = 1- \left( 1 - \min(1, \frac{\alpha_v}{\theta}) \right)^2 \enspace,
\]
using an angular threshold of $\theta = 15^\circ$ (Fig.~\ref{fig:m-ee}).

Lastly, the more specialized \textbf{nested suitability score} $\NS(\Gamma)$ evaluates the largest uniform node radius $R^*$ that fits at every node without causing node--node or node--edge conflicts. For each node $v \in V$, its clearance radius is $R_v = \min(d_{\NN}(v) / 2, d_{\NE}(v))$. With $R^* = \min_{v \in V} R_v$, the score is given by:
\[
\NS(\Gamma) = 1 - \left( 1 - \min \left( 1, \frac{R^*}{\tau} \right) \right)^2 \enspace.
\]
The score reaches $1$ when every node has a clearance of at least $\tau$ and drops quadratically with earlier conflicts (Fig.~\ref{fig:m-ns}).

%%%%%%%%%%%%%%%%%%%%%%%%%%%%%%%%%%%%%%%%%%%%%%%%%%%%%%%%%%%%%%%%%%%%%%%%%%%%%%%%
\section{Consistency Across Views}
\label{sec:consistency}
%%%%%%%%%%%%%%%%%%%%%%%%%%%%%%%%%%%%%%%%%%%%%%%%%%%%%%%%%%%%%%%%%%%%%%%%%%%%%%%%
A reader exploring data through increasingly fine views encounters different diagrams. Reading them is easier if concepts retain their arrangement between views. Preserving this \emph{mental map} is a long-standing goal when a drawing changes~\cite{Misue1995, Purchase2007, Archambault2011}, yet it cannot be captured by a metric of a single diagram. We therefore introduce a metric for mental-map preservation between views.

%%%%%%%%%%%%%%%%%%%%%%%%%%%%%%%%%%%%%%%%%%%%%%%%%%%%%%%%%%%%%%%%%%%%%%%%%%%%%%%%
\subsection{Order Consistency}
\label{subsec:order_consistency}
%%%%%%%%%%%%%%%%%%%%%%%%%%%%%%%%%%%%%%%%%%%%%%%%%%%%%%%%%%%%%%%%%%%%%%%%%%%%%%%%
Let $M_1 \subseteq M_2$ be two attribute selections that provide a coarser and a finer view of $\K$ (Sec.~\ref{subsec:scales}), with line diagrams $\Gamma_1$ and $\Gamma_2$ drawn by the same algorithm. We identify each concept $(A, B) \in \BB(\Scl_1(\K))$ of the coarser scale with the concept of the finer scale $\Scl_2(\K)$ that has the same extent $A$. Each such \emph{shared} concept is thus drawn in both $\Gamma_1$ and $\Gamma_2$. We call the two views a \emph{refinement pair}.

Coordinates of independent layouts share no origin or scale, and added concepts stretch the diagram. We therefore compare the left-to-right order of the shared concepts, which a reader carries between views, as in order-based drawing comparisons~\cite{Bridgeman2000}. The vertical order is mostly fixed, as $p \prec q$ implies $\POS(p)_y < \POS(q)_y$.

Let $\rho_1(c)$ and $\rho_2(c)$ be the ranks of a shared concept $c \in \BB(\Scl_1(\K))$ in the left-to-right order of the shared concepts in $\Gamma_1$ and in $\Gamma_2$, respectively. Of the $n = \binom{|\BB(\Scl_1(\K))|}{2}$ pairs of shared concepts, a pair \emph{keeps} its order if
\[
\delta_\tau(c_1, c_2) = \bigl( \rho_1(c_1) - \rho_1(c_2) \bigr) \bigl( \rho_2(c_1) - \rho_2(c_2) \bigr) > 0 \enspace,
\]
\emph{reverses} it if $\delta_\tau(c_1, c_2) < 0$, and is \emph{tied} ($\delta_\tau(c_1, c_2) = 0$) if neither of its concepts lies left of the other in $\Gamma_1$ or in $\Gamma_2$. Let $k$ and $r$ be the numbers of kept and reversed pairs, and $t_1$ and $t_2$ the numbers of pairs tied in $\Gamma_1$ and in $\Gamma_2$. The \textbf{order consistency score} is
\[
\CO(\Gamma_1, \Gamma_2) = |\tau_b| \quad \text{with} \quad \tau_b = \frac{k - r}{\sqrt{(n - t_1)(n - t_2)}} \enspace,
\]
where $\tau_b$ is Kendall's rank correlation~\cite{Kendall1945}. Mirroring a whole diagram flips its sign but keeps every relation, read the other way round, so it is not an inconsistency. 

The score is invariant under translation, scaling, and monotone rescaling of the horizontal axis. A score of $1$ means that all shared concepts retain their relative order, while $0$ means that equally many pairs retain and reverse theirs. Local reversals lower the score, reflecting the loss of the reader's mental map.

%%%%%%%%%%%%%%%%%%%%%%%%%%%%%%%%%%%%%%%%%%%%%%%%%%%%%%%%%%%%%%%%%%%%%%%%%%%%%%%%
\subsection{Permutation Null}
\label{subsec:permutation_null}
%%%%%%%%%%%%%%%%%%%%%%%%%%%%%%%%%%%%%%%%%%%%%%%%%%%%%%%%%%%%%%%%%%%%%%%%%%%%%%%%
A raw score is difficult to interpret on its own, since the agreement expected by chance depends on the number of shared concepts and the constraints imposed by their order. We therefore compare each score against a null model in which the placement contains no information about the coarser diagram. The finer diagram remains fixed, while the shared concepts are randomly permuted among positions of equal \emph{height}, defined as the length of the longest chain below a shared concept. Unrestricted permutations would include arrangements no line diagram can have and make every algorithm look consistent. For $K = 2000$ such permutations, let $\tau_1, \ldots, \tau_K$ denote the resulting scores. The one-sided $p$-value~\cite{Phipson2010} is
\[
p = \frac{\left| \{j : |\tau_j| \geq |\tau_b|\} \right| + 1}{K + 1} \enspace,
\]
the share of random placements within heights that agree at least as well as the observed score. With $K = 2000$, the minimum is $1 / 2001 \approx 0.0005$. ``Beyond chance'' means beyond random placement within heights, not beyond the lattice's own arrangement.

%%%%%%%%%%%%%%%%%%%%%%%%%%%%%%%%%%%%%%%%%%%%%%%%%%%%%%%%%%%%%%%%%%%%%%%%%%%%%%%%
\section{Experimental Design}
\label{sec:experimental_design}
%%%%%%%%%%%%%%%%%%%%%%%%%%%%%%%%%%%%%%%%%%%%%%%%%%%%%%%%%%%%%%%%%%%%%%%%%%%%%%%%
To evaluate drawing algorithms using our metric set, we constructed a benchmark dataset with four lattice types. First, we exhaustively generated 126 lattices with four meet-irreducible elements (M4) using NextClosure to enumerate every non-isomorphic closure system~\cite{Caspard2003} on a four-element attribute set. Second, we generated 50 lattices from Dirichlet random contexts~\cite{Felde2019} (10 contexts for $|M| \in \{5, 10, \ldots, 25\}$ with $|G|$ at most $2 \cdot |M|$). Third, we selected 18 standard algebraic structures (Boolean, Dedekind, free modular, free distributive, $\ldots$). Lastly, we gathered 30 lattices from established real-world applications of FCA~\cite{GanterFCA2024}. We restrict the evaluation to the 220 of these lattices that all algorithms can draw. The remaining lattices fail mainly because they are too large, so that some algorithms place multiple nodes at the same position or nodes on non-incident edges.

\begin{figure}[t]
    \centering
    $\vcenter{\hbox{\includegraphics[width=0.33\linewidth]{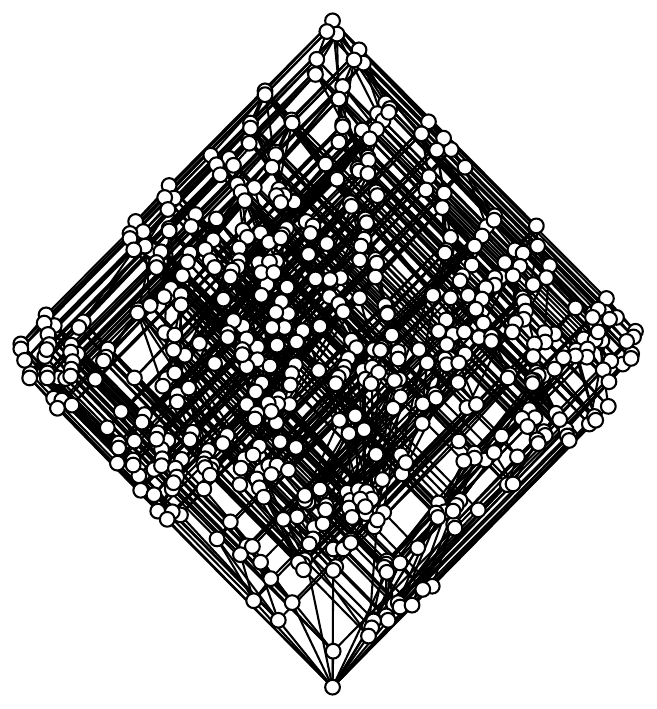}}}$
    $\vcenter{\hbox{\includegraphics[width=0.64\linewidth]{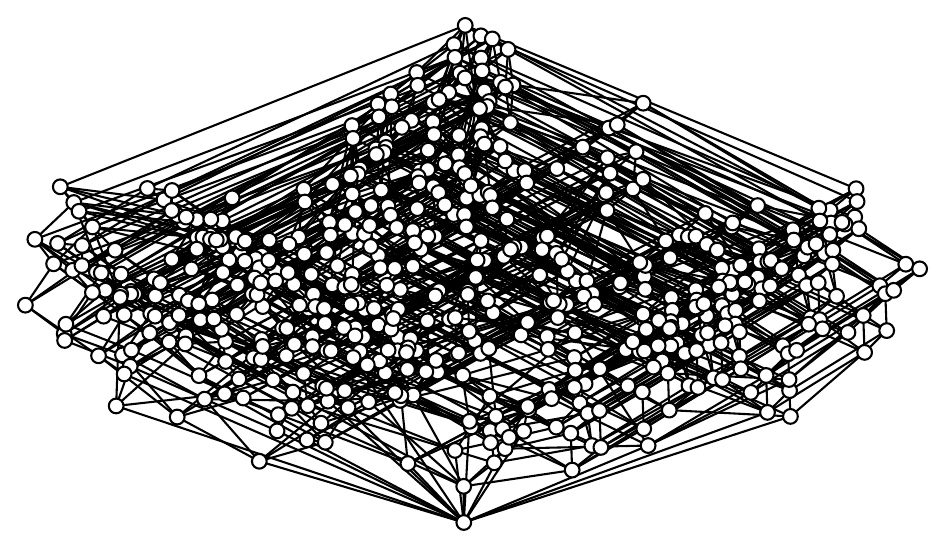}}}$
    \caption{Full-scale line diagrams of the Olympic disciplines (2020) lattice drawn with DimDraw (left) and DimFlux (right). Overlapping nodes and edges make both diagrams unreadable.}
    \label{fig:unreadable}
\end{figure}

To investigate order consistency, we use a separate set of eleven larger contexts whose full line diagrams quickly become unreadable (Fig.~\ref{fig:unreadable}). Five were collected specifically for this study, covering musical instruments, Olympic sports (2024--2028), stars and brown dwarfs within 10\,pc~\cite{Reyle2021} and their planets, and white dwarfs within 40\,pc~\cite{OBrien2024}. Five more come from published FCA applications with documented attribute meanings and at least 60 concepts or 100 objects and attributes: Olympic disciplines (2020), music~\cite{GanterStumme2005}, acute inflammations~\cite{Czerniak2003}, zoo~\cite{Forsyth1990}, and a seasoning planner. The final context, living beings and water~\cite{GanterFCA2024, Hanika2021}, is the standard example from the literature on scale-measures, which our construction reproduces.

\begin{figure*}[t]
    \centering
    \includegraphics[width=\textwidth]{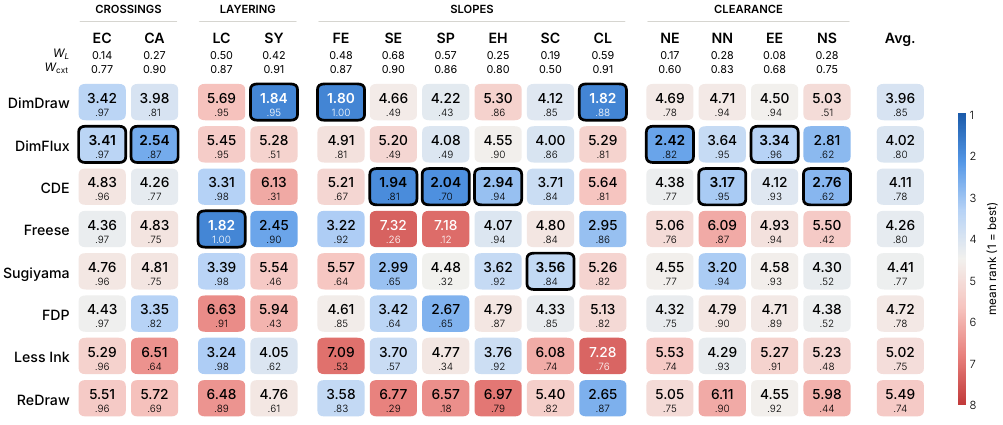}
    \caption{Mean rank (top, 1 = best) and mean score (bottom) of each algorithm per metric over the 220 benchmark lattices, sorted by overall position (right). The top rows give Kendall's $W$ across lattices ($W_L$) and across context types ($W_{\mathrm{cxt}}$).}
    \label{fig:ranks}
\end{figure*}

We derive the views of each context separately, as documented with every view on Zenodo~\cite{NoehreDrawingQuality}. A context's attributes are grouped by the distinctions of its domain, such as the Hornbostel--Sachs instrument families~\cite{Hornbostel1961}, with the groups recorded before any diagram was drawn. A view takes one group, several groups side by side, or one group refined by another through conjunction (Sec.~\ref{subsec:scales}). Disjunctions and negations, which need not yield scale-measures~\cite{Hanika2022}, are excluded, and \emph{ConceptFlow}~\cite{ConceptFlow} verifies every view. Each context thus has 2 to 17 views, 110 in all. Views covering different aspects of the domain, such as what an instrument is made of and how its sound is set going, do not refine one another, so the views of a context form a partial order, not a chain. We draw the 91 views with 12 to 1000 concepts and a width of at least three, and compare each only with the views of its own context that refine it, adjacent or not: 151 refinement pairs. All views of a context have the same attribute and object orders, as reordering the context changes most drawings.

%%%%%%%%%%%%%%%%%%%%%%%%%%%%%%%%%%%%%%%%%%%%%%%%%%%%%%%%%%%%%%%%%%%%%%%%%%%%%%%%
\subsection{Drawing Quality}
\label{subsec:drawing_quality}
%%%%%%%%%%%%%%%%%%%%%%%%%%%%%%%%%%%%%%%%%%%%%%%%%%%%%%%%%%%%%%%%%%%%%%%%%%%%%%%%
We benchmark eight drawing algorithms that optimize for competing soft conditions: layer-based methods, such as the classic approach by \textbf{Sugiyama} et al., first determine $y$-coordinates and then iteratively minimize edge crossings between adjacent layers~\cite{sugiyama1981methods}. Cole et al. (\textbf{CDE}) later extended this approach to a genetic search over layer permutations~\cite{Richard2006}. Instead of minimizing edge crossings, Aeschlimann and Schmid (\textbf{Less Ink}) focus on minimizing the total edge length~\cite{aeschlimann1992drawing}, whereas Zschalig maximizes the conflict distance between nodes and non-incident edges using a force-directed placement (\textbf{FDP}) for attribute-additive diagrams~\cite{ZschaligFDP}. Other force-based approaches expand into higher dimensions to resolve layout conflicts. \textbf{Freese} constructs an initial $3$-dimensional layout using a rank-based $z$-coordinate before projecting it into $\R^2$~\cite{freese2004automated}, while \textbf{ReDraw}, starting from a random placement, embeds the partial order into a higher-dimensional space, iteratively running force-based optimizations on node and line distances while projecting the layout down to $\R^2$~\cite{Duerrschnabel2021, HanikaConexp2019}. From an order-theoretic perspective, \textbf{DimDraw} finds a minimal two-dimensional extension of the order relation, deriving coordinates from positions in the linear extensions~\cite{Duerrschnabel2023}. Building on this approach, \textbf{DimFlux} projects a realizer-embedded layout onto the nearest doubly-additive diagram and maximizes the conflict distance between nodes and non-incident edges~\cite{NOHRE2026109734}.

To evaluate the drawing quality, we test for performance differences using Friedman tests, reporting Kendall's $W$~\cite{Kendall1939} as effect size ($W_L$ for lattice ranking consistency, and $W_{\mathrm{cxt}}$ for the stability across context types). Furthermore, we report both metric scores and algorithm ranks, assigning average ranks for ties. To ensure our results are not biased by differing group sizes, we first average across the four context types for each metric, and then average those results across metric families to produce the final values for our overall ranking. We further investigate metric correlations at two levels, separating those within individual lattices ($\rho_W$) from those between lattice means ($\rho_B$). To relate drawing quality to lattice structure, we measure each lattice's degree of distributivity~\cite{Abdulla26}. Finally, we assess robustness by varying metric parameters and weights, and by adding Gaussian noise to node positions. Results follow in Section~\ref{subsec:quality_results}.

%%%%%%%%%%%%%%%%%%%%%%%%%%%%%%%%%%%%%%%%%%%%%%%%%%%%%%%%%%%%%%%%%%%%%%%%%%%%%%%%
\subsection{Zooming In and Out with Views}
\label{subsec:scaled_views}
%%%%%%%%%%%%%%%%%%%%%%%%%%%%%%%%%%%%%%%%%%%%%%%%%%%%%%%%%%%%%%%%%%%%%%%%%%%%%%%%
On scaled views, we rank the algorithms by order consistency ($\CO$), but consistency alone would reward an algorithm that draws every view equally badly. We therefore also score each drawable view with the quality metrics of Section~\ref{sec:metrics}, and each refinement pair with $\CO$. A score on a view with a dozen concepts is not comparable to one on a view with hundreds, so we rank the algorithms separately for each metric and view, and for each refinement pair by $\CO$, with failed drawings sharing the last places. Metric ranks are averaged within the four families of Section~\ref{sec:metrics}, while $\CO$ forms a fifth family, giving each family equal weight regardless of how many metrics it contains. Each view is weighted by $\log_2 |L|$, and each refinement pair receives the weight of its finer view, shared equally among all pairs ending in it. Larger views thus count more, reflecting the greater demands they place on automatic drawing, but the logarithm prevents them from dominating the ranking: doubling the number of concepts adds only one to a view's weight. Ranks are first averaged within each context, and all contexts weigh equally.

Many views of one context refine one another, and all describe the same objects, so they are not independent. We therefore summarize each of the $N = 11$ contexts by one mean rank per algorithm and treat the contexts as the independent cases. We use ranks, which require neither normally distributed data nor scores on a common scale~\cite{Demsar2006}. Friedman's test~\cite{Friedman1937} checks whether the $k = 8$ algorithms have equal mean ranks across the eleven contexts, using the combined ranking of quality and $\CO$. Since its $\chi^2$ approximation is conservative for small samples, we report the Iman--Davenport statistic $F_F$~\cite{Iman1980} and Kendall's $W$ as effect size, which is $1$ when every context orders the algorithms the same way and $0$ when the algorithms' mean ranks are all equal, as in Section~\ref{subsec:drawing_quality}. When the test rejects this null hypothesis, we compare the best-ranked algorithm with each of the others using Holm's step-down procedure~\cite{Holm1979}. This requires only $k - 1$ comparisons, rather than the $28$ required by the Nemenyi test~\cite{Nemenyi1963}, and consequently offers greater statistical power~\cite{Demsar2006}. Results follow in Section~\ref{subsec:consistency_results}.

%%%%%%%%%%%%%%%%%%%%%%%%%%%%%%%%%%%%%%%%%%%%%%%%%%%%%%%%%%%%%%%%%%%%%%%%%%%%%%%%
\section{Results}
\label{sec:results}
%%%%%%%%%%%%%%%%%%%%%%%%%%%%%%%%%%%%%%%%%%%%%%%%%%%%%%%%%%%%%%%%%%%%%%%%%%%%%%%%
We report the results in two parts. Section~\ref{subsec:quality_results} compares the eight algorithms on the 220 benchmark lattices, and Section~\ref{subsec:consistency_results} on the 91 views of the eleven contexts. All line diagrams and metric results are available on Zenodo~\cite{NoehreDrawingQuality}.

%%%%%%%%%%%%%%%%%%%%%%%%%%%%%%%%%%%%%%%%%%%%%%%%%%%%%%%%%%%%%%%%%%%%%%%%%%%%%%%%
\subsection{Drawing Quality}
\label{subsec:quality_results}
%%%%%%%%%%%%%%%%%%%%%%%%%%%%%%%%%%%%%%%%%%%%%%%%%%%%%%%%%%%%%%%%%%%%%%%%%%%%%%%%
Figure~\ref{fig:ranks} shows the mean rank and mean score of each algorithm on each metric over all 220 lattices. No algorithm leads on more than five of the 14 metrics, reflecting their different design priorities. Overall, DimDraw performs best, aligning with its state-of-the-art status and its user study results~\cite{Duerrschnabel2023}, which show better drawings than Sugiyama and Freese. DimFlux gains on clearance and, as a side effect, on crossing angles. Although its drawings appear more readable to human observers~\cite{NOHRE2026109734}, their varying slopes, a limitation stated there, cost it the top rank. Layer-based approaches such as Sugiyama and CDE perform well on layering metrics, which also benefits edge harmony and slope economy.

The rankings are largely consistent across context types ($W_{\mathrm{cxt}} \geq 0.8$ for nine of 14 metrics, Fig.~\ref{fig:ranks}), with $\SC$ (0.5) and $\NE$ (0.6) showing the greatest variation. CDE performs best on smaller lattices with four meet-irreducibles, while DimDraw leads on random and theory lattices and DimFlux on real-world lattices (Table~\ref{tab:context}). Since the context types also differ in lattice size (median 9 elements for M4 versus 18--22 for the other types), a separate size analysis investigates how performance changes as lattices grow. Layered methods lose rank in slope conformance ($\SC$) and verticality ($\FE$), whereas DimDraw and FDP improve significantly. For lattices with $|L| \leq 20$, DimFlux and CDE provide the most clearance for nested diagrams, with mean $\NS$ scores of 0.83 and 0.82, respectively, outperforming all other algorithms. As lattice size increases, the clearance naturally decreases across all algorithms, with mean $\NS$ falling to $\leq 0.3$ for $|L| > 20$ and $\leq 0.15$ for $|L| > 40$.

\begin{figure}[t]
    \centering
    \includegraphics[width=\linewidth]{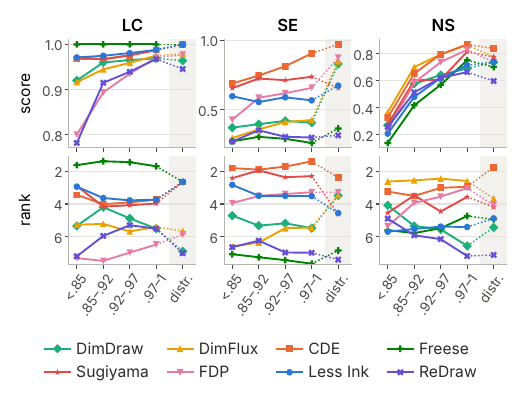}
    \caption{Absolute scores (top) and mean ranks (bottom) by distributivity degree $1 - I_{\text{distr}}(L)$~\cite{Abdulla26}, the share of element triples generating a distributive sublattice, for non-distributive lattices, with distributive lattices shaded on the right.}
    \label{fig:distr}
\end{figure}

Distributive lattices are known to be easier to draw~\cite{Wille1989, GanterFCA2024}. We therefore examine how drawing quality relates to the degree of distributivity~\cite{Abdulla26}, considering absolute scores and relative algorithm ranks separately (Fig.~\ref{fig:distr}). Among non-distributive lattices of the same size, all algorithms achieve higher scores as the distributivity degree increases (partial Spearman $\rho$ by metric: $\SP$~$+0.80$, $\FE$~$+0.71$, $\LC$~$+0.60$, $\SC$~$+0.58$, $\NE$~$+0.57$, $\NS$~$+0.52$). Thus, lattices closer to distributivity are indeed easier to draw well. The algorithm rankings remain largely unchanged as the distributivity increases, with shifts of at most 0.7 rank positions per standard deviation. 100\% distributivity causes larger changes: DimFlux improves by 2.5 ranks on $\SE$, Sugiyama drops by 2.4, CDE improves by 1.6 on $\NS$, and DimDraw drops by 2.1 on $\LC$.

\begin{table}[t]
    \centering
    \caption{Mean ranks for each context type, averaged across metrics within each family and then equally across families.}
    \label{tab:context}
    \footnotesize\setlength{\tabcolsep}{5pt}
    \begin{tabular}{lrrrr}
        \toprule
        Algorithm & M4 & Random & Real-world & Theory \\
        \midrule
        DimDraw & 4.38 & \textbf{3.75} & 3.86 & \textbf{3.86} \\
        DimFlux & 4.55 & 3.81 & \textbf{3.78} & 3.93 \\
        CDE & \textbf{3.96} & 4.22 & 4.14 & 4.13 \\
        Freese & 4.22 & 4.19 & 4.24 & 4.40 \\
        Sugiyama & 4.20 & 4.69 & 4.21 & 4.54 \\
        FDP & 4.70 & 4.71 & 5.01 & 4.45 \\
        Less Ink & 4.72 & 5.22 & 5.26 & 4.88 \\
        ReDraw & 5.27 & 5.41 & 5.49 & 5.81 \\
        \midrule
        $N_{\mathrm{valid}}$ & 126 & 42 & 34 & 18 \\
        \bottomrule
    \end{tabular}
\end{table}

Layered algorithms place each node according to its longest path from $\top$ to $\bot$, while $\LC$ measures how well the $y$-coordinates of all nodes match their ranks (Sec.~\ref{subsec:layering}). A node's layer and its rank coincide exactly when every element lies on a chain of maximum length, which holds for \emph{graded} lattices; modular and distributive lattices are always graded. Sugiyama, CDE, and Less Ink achieve $\LC = 1.0$ across all graded lattices (including the 47 non-modular ones), whereas they reach this mark on at most 5\% of non-graded instances. Moreover, Freese achieves $\LC = 1.0$ for every single lattice, as it builds directly on the target rank. Among non-graded lattices, the proportion of elements off a maximum-length chain drops from 38\% to 19\% as the degree of distributivity increases ($\rho = -0.21$), explaining the steadily improving $\LC$ scores.

\begin{figure}[t]
  \centering
  \includegraphics[width=\columnwidth]{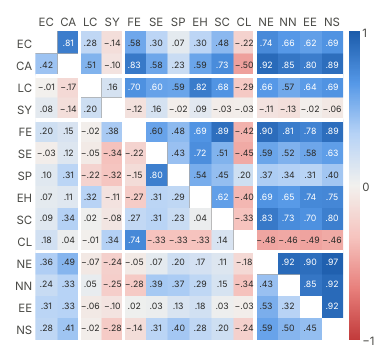}
  \caption{Spearman correlations among the 14 metrics. The lower triangle shows within-lattice correlations ($\rho_W$) across algorithms, pooled over lattices. The upper triangle shows between-lattice correlations ($\rho_B$) of lattice means. White lines separate metric families.}
  \label{fig:correlation}
\end{figure}

Correlations between metrics differ between lattices and within a lattice (Fig.~\ref{fig:correlation}). Across lattices, metric scores are strongly correlated with each other, largely because larger lattices are harder to draw well on almost all criteria (12 of 14 lattice-mean scores correlate with $\log_2|L|$, with $|\rho|$ up to $0.88$). Within a fixed lattice, the metric scores of its drawings by the different algorithms correlate considerably more weakly (median $|\rho_W|=0.22$), indicating that the metrics capture largely distinct aspects of drawing quality. Pairs of metrics from the same family also correlate more strongly than pairs from different families (median $|\rho_W|=0.32$ vs.\ $0.17$). The strongest trade-offs involve $\CL$ against $\NN$, $\SE$, $\SP$, and $\EH$ ($\rho_W\approx-0.33$), and $\SY$ against $\SE$ and $\SP$ ($-0.34$ and $-0.32$). Thus, straighter, more vertical chains tend to come at the cost of a wider range of slopes and closer node placement. Some metrics are positively associated, such as $\SP$ and $\SE$ ($\rho_W=0.38$), suggesting that more uniform slopes also tend to be closer to the ideal slope. These within-lattice correlations are robust: of the 49 metric pairs with $|\rho_W|\ge 0.2$, 48 keep their sign in each of the four context types and when any single algorithm is excluded.

The parameters within each metric, such as thresholds and tolerances, have little effect on the overall ranking. Varying them across a broad range around their default values leaves the ranking nearly unchanged (Kendall $\tau\ge 0.93$). The rankings on individual metrics are more sensitive, particularly to $\SC$'s canonical angles ($\tau=0.21$), $\EE$'s angular tolerance ($0.36$), and $\NE$'s distance threshold ($0.43$). The weights with which the metrics are combined into the overall ranking have a greater influence (Table~\ref{tab:weights}). Instead of weighting the four families equally, we sample the weights of the 14 metrics uniformly. Across these weight combinations, CDE, DimDraw, or DimFlux rank first in $98\,\%$ of cases, while Less Ink occupies one of the bottom two positions in $76\,\%$. Overall, the results show a consistent separation into three groups, with DimDraw, DimFlux, and CDE leading, Sugiyama, Freese, and FDP in the middle, and Less Ink and ReDraw at the bottom. The ordering within the leading group depends more strongly on the chosen weights. Finally, the metrics are largely robust to small perturbations of the input drawings. Adding Gaussian noise with a standard deviation of $1\,\%$ of the mean edge length to the node coordinates preserves Spearman correlations of at least $0.84$ for all metrics except $\SE$ and $\SP$. Their greater sensitivity arises because the $1^\circ$ tolerance can separate slopes that were previously identical.

\begin{figure*}[t]
    \centering
    \includegraphics[width=\textwidth]{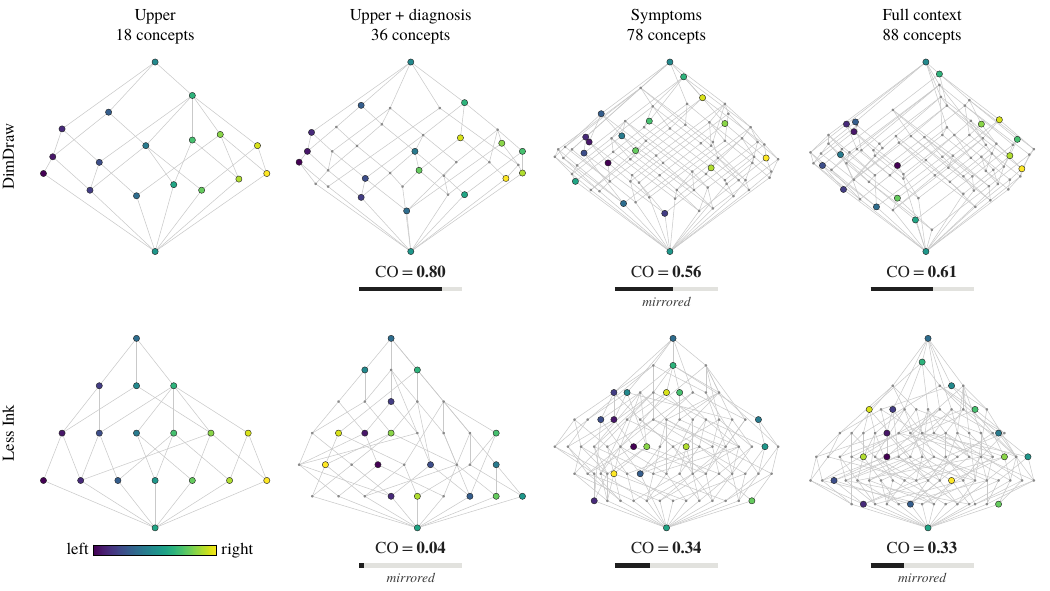}
    \caption{Best (top, DimDraw) and worst (bottom, Less Ink) deterministic algorithm on the diagnosis context, among those drawing every view: the 18-concept view of upper-tract signs, two refinements, and the full 88-concept lattice. Concepts of the first view are colored by their left-to-right position in it and tracked across panels; $\CO$ measures agreement with the first view. \emph{Mirrored} panels are shown flipped back.}
    \label{fig:ladder}
\end{figure*}

%%%%%%%%%%%%%%%%%%%%%%%%%%%%%%%%%%%%%%%%%%%%%%%%%%%%%%%%%%%%%%%%%%%%%%%%%%%%%%%%
\subsection{Consistency Across Views}
\label{subsec:consistency_results}
%%%%%%%%%%%%%%%%%%%%%%%%%%%%%%%%%%%%%%%%%%%%%%%%%%%%%%%%%%%%%%%%%%%%%%%%%%%%%%%%
Table~\ref{tab:views} shows the results for the 91 views of the eleven contexts. The leftmost column confirms the observation of Section~\ref{subsec:quality_results} that DimDraw performs best on quality, here followed by DimFlux and Sugiyama. Not every algorithm draws every view (column \emph{Drawn}): Freese produces 17 diverged layouts and ReDraw 11 unusable ones, CDE declines 22 views, and FDP does not terminate on the 12 views with two attributes of equal extent. A failed drawing ranks last and also fails its refinement pairs, so failures lower both ranks.

\begin{table}[t]
    \centering
    \small
    \caption{Ranking robustness across $10^4$ uniformly sampled weightings from the symmetric Dirichlet distribution $\mathrm{Dir}(\mathbf{1})$, applied to the 14 metrics (left) or 4 equally weighted families (right). For each algorithm, the mean overall rank $\mathbb{E}[r]$ and the share (\%) of weightings yielding rank $1$, a top-three rank ($r\leq3$), or rank $8$ are reported. Default: equal family weights. Bold: best per column.}
    \label{tab:weights}
    \setlength{\tabcolsep}{3pt}
    \begin{tabular*}{\columnwidth}{@{\extracolsep{\fill}}lrrrrrrrr@{}}
        \toprule
        & \multicolumn{4}{c}{Metric weights} & \multicolumn{4}{c}{Family weights} \\
        \cmidrule(lr){2-5} \cmidrule(lr){6-9}
        Algorithm & $\mathbb{E}[r]$ & $r{=}1$ & $r{\le}3$ & $r{=}8$ & $\mathbb{E}[r]$ & $r{=}1$ & $r{\le}3$ & $r{=}8$ \\
        \midrule
        DimDraw & 2.48 & 35 & 74 & 0 & \textbf{2.14} & 23 & \textbf{91} & 0 \\
        DimFlux & 2.66 & 16 & 78 & 0 & 2.72 & \textbf{41} & 70 & 0 \\
        CDE & \textbf{1.91} & \textbf{46} & \textbf{91} & 0 & 2.80 & 12 & 71 & 0 \\
        Freese & 5.02 & 2 & 20 & 0 & 3.86 & 24 & 43 & 0 \\
        Sugiyama & 4.08 & 0 & 30 & 0 & 4.51 & 0 & 12 & 0 \\
        FDP & 5.17 & 0 & 6 & 0 & 5.62 & 0 & 7 & 5 \\
        Less Ink & 7.01 & 0 & 0 & 29 & 6.49 & 0 & 7 & 9 \\
        ReDraw & 7.66 & 0 & 0 & 70 & 7.87 & 0 & 0 & 87 \\
        \bottomrule
    \end{tabular*}
\end{table}

\begin{table}[t]
    \centering
    \caption{Mean ranks on scaled views, weighted by $\log_2 |L|$ and equally per context, and mean place in the eleven contexts (Friedman test). \emph{Drawn}: views drawn (of 91). Bold: best per column.}
    \label{tab:views}
    \footnotesize\setlength{\tabcolsep}{3pt}
    \begin{tabular}{lrrrrrrr}
        \toprule
                 & \multicolumn{3}{c}{Weighted mean rank} & \multicolumn{3}{c}{Mean place in context} & \\
        \cmidrule(lr){2-4}\cmidrule(lr){5-7}
        Algorithm & Qual. & $\CO$ & Comb. & Qual. & Cons. & Comb. & Drawn \\
        \midrule
        DimDraw  & \textbf{3.15} & \textbf{3.36} & \textbf{3.19} & \textbf{1.18} & 2.91 & \textbf{1.18} & 91 \\
        DimFlux  & 3.73 & 3.42 & 3.67 & 2.55 & \textbf{2.73} & 2.18 & 91 \\
        Sugiyama & 4.26 & 3.62 & 4.14 & 4.00 & 3.09 & 4.00 & 91 \\
        FDP      & 4.74 & 4.20 & 4.64 & 4.82 & 4.27 & 4.82 & 79 \\
        Freese   & 4.59 & 5.29 & 4.73 & 4.82 & 6.00 & 5.00 & 74 \\
        Less Ink & 4.80 & 4.75 & 4.79 & 6.00 & 4.91 & 5.55 & 91 \\
        CDE      & 4.93 & 5.65 & 5.07 & 5.27 & 5.82 & 5.91 & 69 \\
        ReDraw   & 5.80 & 5.69 & 5.78 & 7.36 & 6.27 & 7.36 & 80 \\
        \bottomrule
    \end{tabular}
\end{table}

On order consistency ($\CO$), DimDraw has the best weighted mean rank and DimFlux the best mean place in context; only CDE, Freese, and ReDraw are significantly behind DimFlux after Holm correction ($W = 0.36$). Of the 921 \emph{comparisons} (refinement pairs for which an algorithm drew both views), 599 keep the order beyond chance ($p < 0.05$, Sec.~\ref{subsec:permutation_null}), and at least half in every context ($51$--$88\,\%$). Mirroring (the left-to-right order flips) is common: 168 comparisons have $\tau_b < -0.5$. Signed $\tau_b$ would favor Sugiyama, Less Ink, and FDP, largely through mirrored agreement. Figure~\ref{fig:ladder} illustrates the measure on one ladder of views: DimDraw keeps much of the arrangement as the view grows ($\CO$ from $0.56$ to $0.80$), with better crossings, slopes, and clearance, while Less Ink keeps almost none of it at the first step ($0.04$) and about a third later, in flat, layered diagrams that are better only on layering. Over all views of this context, both rank low on consistency (DimDraw $4.88$, Less Ink $6.00$), so the figure illustrates $\CO$, not the ranking.

Combining quality and consistency, DimDraw is first in nine of the eleven contexts, behind FDP on the exoplanet context by $0.06$ and behind DimFlux on music by $0.02$, and first for every weighting of quality and consistency. The algorithms differ markedly ($F_F = 20.6$, $p < 10^{-6}$, Kendall's $W = 0.67$). After Holm correction, DimDraw outperforms six of the seven alternatives. DimFlux, the runner-up, is not significantly different from DimDraw ($p = 0.34$), despite ranking below it in ten of the eleven contexts. The conclusion holds without the smallest context, with the three astronomy contexts counted as one case, and with every view weighted equally, which keeps the first three places and ReDraw last and moves Freese from fifth to fourth, ahead of FDP.

%%%%%%%%%%%%%%%%%%%%%%%%%%%%%%%%%%%%%%%%%%%%%%%%%%%%%%%%%%%%%%%%%%%%%%%%%%%%%%%%
\section{Limitations}
\label{sec:limitations}
%%%%%%%%%%%%%%%%%%%%%%%%%%%%%%%%%%%%%%%%%%%%%%%%%%%%%%%%%%%%%%%%%%%%%%%%%%%%%%%%
Our metrics reflect established conventions for lattice line diagrams, but their relationship to actual readability remains to be established through user studies~\cite{Burch2021,Horn24}. Some may also favor algorithms that explicitly optimize the corresponding criteria: $\LC$ reflects the rank used by Freese, $\EC$ measures the crossings minimized by Sugiyama and CDE, and $\NE$ captures the conflict distance maximized by FDP and DimFlux. By design, $\CO$ considers only the horizontal ordering of shared concepts, since their vertical positions are constrained by the order relation. Whether vertical ordering also influences how users read diagrams remains an open question. The benchmark complements real-world lattices with synthetic ones to cover lattice structures systematically, while the analysis of views covers eleven contexts, since each requires attribute groupings defined by hand. Moreover, the views were designed by the authors rather than domain experts. Although they follow established domain distinctions and were defined before drawing, experts might group the attributes differently.
%%%%%%%%%%%%%%%%%%%%%%%%%%%%%%%%%%%%%%%%%%%%%%%%%%%%%%%%%%%%%%%%%%%%%%%%%%%%%%%%
\section{Conclusion}
\label{sec:conclusion}
%%%%%%%%%%%%%%%%%%%%%%%%%%%%%%%%%%%%%%%%%%%%%%%%%%%%%%%%%%%%%%%%%%%%%%%%%%%%%%%%
We introduced 14 lattice-specific quality metrics across four families, covering edge crossings, layering, slopes, and visual clearance, and used them to benchmark eight drawing algorithms. The metrics prove robust to variations in thresholds and tolerances, with overall rankings remaining nearly unchanged (Kendall $\tau \geq 0.93$), and show little redundancy, with a median within-lattice correlation of $|\rho_{\mathrm{W}}|=0.22$. DimDraw performs best overall, closely followed by DimFlux, whose gains in visual clearance come at the cost of less consistent slopes. We also proposed a framework for evaluating drawing algorithms across scaled views. Order consistency captures how well the left-to-right order of shared concepts is preserved as a view is refined, while a permutation-based null model distinguishes genuine agreement from chance. DimDraw also leads on scaled views, while DimFlux ranks first on order consistency, though not significantly ahead of DimDraw and Sugiyama. The metrics provide a consistent benchmark for new lattice drawing algorithms, extend naturally to diagrams of partially ordered sets, and could serve as objectives in layout algorithms or as a refinement step to straighten DimFlux drawings.

%%%%%%%%%%%%%%%%%%%%%%%%%%%%%%%%%%%%%%%%%%%%%%%%%%%%%%%%%%%%%%%%%%%%%%%%%%%%%%%%
\paragraph*{Future Work.}
%%%%%%%%%%%%%%%%%%%%%%%%%%%%%%%%%%%%%%%%%%%%%%%%%%%%%%%%%%%%%%%%%%%%%%%%%%%%%%%%
Mirroring across views deserves further investigation. In 168 of the 921 comparisons, the shared concepts largely retain their relative order but in reverse, a pattern exhibited by every algorithm, including the seven deterministic ones. Since most quality criteria are invariant under reflection, this suggests that an algorithm's orientation may depend on how it breaks ties based on its input. Understanding what determines this orientation could reveal whether mirroring can be avoided. Drawing finer views with the coarser diagram as an anchor could preserve the arrangement readers have already seen. Finally, a user study could test whether consistent views help readers move between them.

%%%%%%%%%%%%%%%%%%%%%%%%%%%%%%%%%%%%%%%%%%%%%%%%%%%%%%%%%%%%%%%%%%%%%%%%%%%%%%%%
\paragraph*{Acknowledgements}
%%%%%%%%%%%%%%%%%%%%%%%%%%%%%%%%%%%%%%%%%%%%%%%%%%%%%%%%%%%%%%%%%%%%%%%%%%%%%%%%
We used Claude to support the implementation, as well as for grammar correction and language polishing.

\bibliographystyle{eg-alpha-doi}
\bibliography{bibliography}

\end{document}